%% file: main.tex
\pdfoutput=1
\documentclass[compsoc,conference,a4paper,10pt,times]{IEEEtran}
\IEEEoverridecommandlockouts
\usepackage{cite}
\usepackage{amsmath,amssymb,amsfonts}
\usepackage{algorithmic}
\usepackage{graphicx}
\usepackage{textcomp}
\usepackage{bmpsize}
\usepackage{xcolor}
\usepackage{lipsum}
\usepackage{todonotes}
\usepackage{fancyvrb}
\usepackage{booktabs}
\usepackage{float}
\usepackage{tikz}
\usepackage[T1]{fontenc}

\usepackage{flafter}

\usetikzlibrary{arrows.meta}
\definecolor{artifact}{HTML}{F26B3A}
\definecolor{fix}{HTML}{1F5FBF}

\usepackage[colorlinks=true,urlcolor=black]{hyperref}
\def\BibTeX{{\rm B\kern-.05em{\sc i\kern-.025em b}\kern-.08em
    T\kern-.1667em\lower.7ex\hbox{E}\kern-.125emX}}
\begin{document}

\title{Building Better WebAssembly Decompilers with Large Language Models}

\author{\IEEEauthorblockN{Emmanuele Massidda}
\IEEEauthorblockA{University of Cagliari}
\and
\IEEEauthorblockN{Davide Balzarotti}
\IEEEauthorblockA{EURECOM}
\and
\IEEEauthorblockN{Giorgio Giacinto}
\IEEEauthorblockA{University of Cagliari}
}

\maketitle
\begin{abstract}
WebAssembly is becoming widely used beyond the browser, but the tools available to decompile and understand it, and therefore to recognize malicious or vulnerable modules, remain far less mature than those for native code. Recent work has explored the use of Large Language Models (LLMs) for decompilation tasks, as they can infer information such as variable names and types from context, yet they are also prone to hallucinations. In this work, we study how LLMs can contribute to WebAssembly decompilation by employing them in different stages of our pipeline. First, we use a coding agent to extend Ghidra's WebAssembly plugin and develop a tool that converts its output into standard C, obtaining a deterministic \emph{static stage} that runs without any model. On top of the static stage, we compare three uses of an LLM: a single refinement pass, a loop with compiler feedback, and a loop with test feedback. We evaluate them on 1{,}131 C functions, each compiled at four optimization levels. The static stage alone raises the share of samples that pass their tests from 13.8\% with the original Ghidra plugin to 88.1\%. A single refinement pass improves readability but lowers this share to 84.7\%, compiler feedback brings it to 88.8\%, and test feedback raises it to 97.1\%. Overall, the LLM contributes most to correctness when used to build the static stage, whereas at runtime it primarily improves readability and requires a signal of failure to avoid introducing errors.
\end{abstract}


\input{sections/introduction}

\input{sections/background}

\input{sections/motivation}

\input{sections/related_work}

\input{sections/methodology}

\input{sections/results}

\input{sections/discussion}

\input{sections/conclusions}

\section*{Acknowledgments}
The extensions to the Ghidra WebAssembly plugin and the static cleaner (Sections~\ref{subsec:decompilation} and~\ref{subsec:cleaner}) were developed with Claude Code, using models of the Claude family (Sonnet 5, Fable 5, Opus 4.8, and Opus 5), under our supervision, as detailed in Section~\ref{subsec:dataset}.

\bibliographystyle{IEEEtran}
\bibliography{main}

\renewcommand{\dbltopfraction}{0.85}
\appendices

\input{appendix}

\end{document}

%% file: sections/introduction.tex
\section{Introduction}
Initially introduced to support high-performance applications on the Web,
WebAssembly has now become a standard delivery format beyond the browser: it runs in serverless platforms, edge workers, IoT devices, and embedded systems through standalone runtimes such as Wasmtime~\cite{wasmtime_git} and WasmEdge~\cite{WasmEdge_git} \cite{wasm_runtimes_survey}. 
If in 2019 more than half of the sites serving Wasm used it for cryptomining or obfuscation \cite{wasm_in_the_wild}, by 2021 that share had already fallen below 1\% \cite{wasm_empirical_study}. Nonetheless, the need to inspect the contents and behavior of Wasm modules remains. In fact, roughly two-thirds of real-world binaries are compiled from memory-unsafe languages such as C and C++, and 21\% import potentially dangerous APIs from their host environment~\cite{wasm_empirical_study}. 
Moreover, recent work has investigated the security implications of memory vulnerabilities in WebAssembly, showing how they may enable more severe attacks in web environments~\cite{lehmann_old_new, massidda_secrypt, wasm_corrias}, as well as the use of Wasm modules to obfuscate malicious payloads beyond the web, including in the Android ecosystem~\cite{soi2026androwasm}. 
Understanding the behavior of a Wasm module often requires decompilation, yet the tooling available for WebAssembly remains considerably less mature than that for native code, as discussed in Section~\ref{sec:motivation}. 
For most applications, it is not necessary for the decompiler to perfectly reconstruct the original source code. 
Instead, its output should allow an analyst to recognize an algorithm, identify a vulnerability, or determine whether a routine is malicious. 
Thus, the recovered code does not necessarily need to compile, nor is it expected to match the original source exactly: Ghidra's output \cite{ghidra_git}, for instance, satisfies neither condition and is nonetheless widely used in reverse engineering tasks. 

While available tools may provide a useful starting point, they still have many limitations and are insufficient to reliably understand the behavior of a Wasm module. 
While a static decompiler might be able to faithfully recover
the application control flow and its arithmetic operations, identifiers become placeholders (e.g., \texttt{param1} or \texttt{local\_c}), types degrade to machine-level approximations (\texttt{undefined4}), and a struct field access is indistinguishable from arbitrary pointer arithmetic. Since the decompiler has no notion of the purpose of the code, it has no basis on which to recover those important pieces of information.
Figure~\ref{fig:lost_info} shows an example of a Ghidra output for three functions that read a field of a structure, an element of an array, and an integer at a given offset in a buffer. 
Once compiled, the three functions consist of the same two WebAssembly instructions, which load a 32-bit value located four bytes after the address received as argument, and Ghidra accordingly produces the same output for all of them. Unless the module is distributed with debug information, the names, types, and layout of the data are not present in it, so no analysis of the module alone can determine which of the three functions it was compiled from. Yet this is the information an analyst needs to understand what the code is for: the expression \texttt{*(int *)(param1 + 4)} shows which bytes are read, but not whether they hold the age of a person, an element of a list, or a field of a message.

\input{figures/fig_lost_info}

This is where Large Language Models (LLMs) become relevant for decompilation. 
Unlike traditional static-analysis tools, an LLM has been trained on large amounts of source code, and can therefore associate sequences of operations with known algorithms, recognize recurring implementation patterns, and use the context in which a routine or variable appears to infer its purpose. For example, if it observes that a pointer is used to access an array, it can improve readability by reconstructing appropriate array-access syntax, and suggest identifier names that better reflect their values. 
Previous work has applied LLMs to WebAssembly by giving the model the \texttt{wat} text directly~\cite{wadec, stacksight}, but a large share of the recovered code does not reproduce the original behavior, and, to the best of our knowledge, no prior work has evaluated an LLM as a refinement step on top of a WebAssembly decompiler (Section~\ref{sec:related}).

In this work, we evaluate how and to what extent a language model can contribute to WebAssembly decompilation
in two different ways. First, instead of feeding a model the code decompiled by Ghidra with its WebAssembly plugin, we used a coding agent to improve the decompilation itself with static tools. 
Specifically, the agent, under our supervision, extended the Ghidra Wasm plugin~\cite{ghidrawasm_github} to reconstruct variadic calls and to show constant data and global variables in the decompiled code. Additionally, we used the agent to develop a Python-based tool, referred to as the ``cleaner'', to normalize the decompiled code using a rule-based approach that relies exclusively on information available within the module. These tools are completely static and run without any model, so the pipeline's starting point is fully deterministic. Then on top of this baseline, which we call the \emph{static stage}, we compare three uses of an LLM, corresponding to the configurations found in the literature \cite{llm_decompilation_survey, llm4decompile, decllm}: (i) a single refinement pass, (ii) the same pass inside a feedback loop that returns compiler errors to the model, and (iii) the same feedback loop extended with test failures. 

Each output is evaluated by recompiling the recovered function, linking it against the original test suite, and executing it. 
When the recovered code fails to build, and therefore cannot be executed, we evaluate its semantic equivalence by using an LLM-based judge, an approach recently adopted to assess decompiler output quality \cite{decompilebench}.
For this we employ another model, from a different family than the one used for recovery, in two roles. As a \emph{semantic judge}, it receives the original source and the recovered code and assesses whether they preserve the same semantics and compute the same result. As a \emph{readability judge}, it rates the recovered code on a scale of 1 to 5 across dimensions such as identifier naming, type recovery, control-flow clarity, and overall readability. These dimensions are inspired by recent LLM-based evaluations of decompiled code quality \cite{llm_decompilation_survey, decompilebench}.

The results of our experiments on 4{,}524 WebAssembly samples, obtained by compiling 1{,}131 C functions at four optimization levels, show the importance of using LLMs to first improve static tools rather than simply to post-process their output. 
The functions recovered while using Ghidra's original plugin pass their tests in only 13.8\% of cases. Our extended plugin already raises this share to 41.7\%, and the static cleaner to a stunning 88.1\%, without involving any model at runtime. It is also very interesting to note how asking the LLM to further refine the generated code lowers the results to 84.7\%, breaking more functions than it repairs. Adding compiler errors and allowing the model to perform this step in a loop brings almost every output to build successfully and correctness back to 88.8\%, essentially the level of the static stage. Only when the test failures are also fed back to the LLM does correctness rise substantially, reaching 97.1\%. 
Applied directly to the output of the original plugin, the same three configurations reach only 65.9\%, 76.2\%, and 84.4\%, all below the static stage alone. Our code, dataset, results, and the extended plugin are available online~\cite{anon_code, anon_plugin}.

%% file: figures/fig_lost_info.tex
\begin{figure*}[tb]
\centering
\begin{minipage}[b]{0.6\linewidth}
\begin{Verbatim}[fontsize=\scriptsize,commandchars=\\\{\}]
struct person \{ int id; int age; \};

int f1(struct person *p) \{ return \textcolor{fix}{p->age}; \}
int f2(int *values)      \{ return \textcolor{fix}{values[1]}; \}
int f3(char *buffer)     \{ return \textcolor{fix}{*(int *)(buffer + 4)}; \}
\end{Verbatim}
\centering\footnotesize (a) Original source

\vspace{1em}
\begin{Verbatim}[fontsize=\scriptsize,commandchars=\\\{\}]
(func $f1 (type 1) (param i32) (result i32)
  local.get 0
  \textcolor{artifact}{i32.load offset=4})
(func $f2 (type 1) (param i32) (result i32)
  local.get 0
  \textcolor{artifact}{i32.load offset=4})
(func $f3 (type 1) (param i32) (result i32)
  local.get 0
  \textcolor{artifact}{i32.load offset=4})
\end{Verbatim}
\centering\footnotesize (b) WebAssembly module, in \texttt{wat} format
\end{minipage}\hfill
\begin{minipage}[b]{0.36\linewidth}
\begin{Verbatim}[fontsize=\scriptsize,commandchars=\\\{\}]
int export::f1(int param1)
\{
  return \textcolor{artifact}{*(int *)(param1 + 4)};
\}

int export::f2(int param1)
\{
  return \textcolor{artifact}{*(int *)(param1 + 4)};
\}

int export::f3(int param1)
\{
  return \textcolor{artifact}{*(int *)(param1 + 4)};
\}
\end{Verbatim}
\centering\footnotesize (c) Ghidra's output
\end{minipage}
\caption{Three functions that read a field of a structure, an element of an array, and an integer at a given offset in a buffer (a). Compiled at \texttt{-O1}, they consist of the same two WebAssembly instructions (b), and Ghidra produces the same output for all of them (c).}
\label{fig:lost_info}
\end{figure*}

%% file: sections/background.tex
\section{Background}
\label{sec:background}

This section introduces the fundamental concepts on which the rest of the paper relies. In Section~\ref{subsec:bg-wasm}, we describe WebAssembly and the structure of its modules. In Section~\ref{subsec:bg-emscripten}, we explain how Emscripten compiles programs at different optimization levels. Next, in Section~\ref{subsec:bg-decompilation}, we introduce disassembly and decompilation, highlight their differences, and discuss how they apply to WebAssembly. Finally, in Section~\ref{subsec:bg-llm}, we summarize the aspects of large language models relevant to our approach.

\subsection{WebAssembly}
\label{subsec:bg-wasm}
WebAssembly (Wasm) is a binary instruction format designed as a portable compilation target for languages such as C, C++, and Rust~\cite{wasm_2017}. It was introduced to run code in web browsers at near-native speed, but recently it has also been used outside the browser in standalone runtimes such as Wasmtime~\cite{wasmtime_git}. A Wasm program is distributed as a \emph{module}, which a virtual machine validates and then executes in a sandbox. The module cannot access the system on its own, and can interact with its environment only through the functions that the host makes available to it~\cite{wasmspec}.

The virtual machine is a stack machine: instructions take their operands from a stack and push their results onto it. Its basic values are 32- or 64-bit integers or floating-point numbers. Code is organized into functions, which receive parameters and can declare local variables, both of which are referred to by position rather than by name. Control flow is structured, meaning that instead of jumping to arbitrary addresses, code is grouped into nested blocks and loops, and a branch can only jump to the end of an enclosing block or back to the start of an enclosing loop. Data that cannot be stored in local variables, such as arrays, structures, and strings, is stored in \emph{linear memory}, a single contiguous array of bytes accessed via integer addresses.

A module is organized into sections, each describing one kind of content~\cite{wasmspec}. These include the function signatures and bodies, the global variables, the size of the linear memory and the data used to initialize it, the tables used for indirect calls via function pointers, and the functions imported from or exported to the host. Inside the module, functions are identified by numbers, and their names are retained only if specified at compile time. In addition to the binary format, the WebAssembly specification defines a text format, called \texttt{wat}, that represents the same module in a readable form. Figure~\ref{fig:lost_info}b shows three small functions in this format.

\subsection{Compiling C to WebAssembly}
\label{subsec:bg-emscripten}
Emscripten is an open-source toolchain that compiles C and C++ programs to WebAssembly~\cite{emcc_git}. Its compiler driver, \texttt{emcc}, is used in the same way as \texttt{gcc} or \texttt{clang}, and relies on the LLVM compiler infrastructure~\cite{llvm}. Each source file is first compiled by \texttt{clang} into a WebAssembly object file. The linker, \texttt{wasm-ld}, then combines the object files with the parts of the C standard library and the runtime support the program uses, producing a single module. The C library is derived from musl~\cite{musl}, with memory allocation provided by dlmalloc~\cite{dlmalloc}; both are linked statically, so even a small program results in a module with many more functions than its source defines. By default, Emscripten also generates JavaScript glue code that loads the module in a browser or in Node.js. Alternatively, it can produce a standalone module that obtains system services via the WebAssembly System Interface (WASI)~\cite{wasi} and can run without JavaScript in runtimes such as Wasmtime~\cite{wasmtime_git}.

Like a native compiler, \texttt{emcc} supports optimization levels from \texttt{-O0} to \texttt{-O3}~\cite{emscripten_optimizing}. At \texttt{-O0}, the code follows the source closely, and all local variables and parameters are stored in a stack that the compiler maintains in linear memory, so each use of a variable becomes a load or a store. From \texttt{-O1}, LLVM moves the variables that do not need an address into Wasm locals, removes redundant computations, and restructures loops. From \texttt{-O2}, Emscripten also optimizes the linked module with Binaryen~\cite{binaryen}, which processes it as a whole, including the library functions, and can therefore move code from one function to another, for example, by inlining a library function into its caller. 
In general, the higher the optimization level, the further the code's structure is from its original source.

\subsection{Disassembly and Decompilation}
\label{subsec:bg-decompilation}
A compiled program can be inspected at two levels of abstraction. \emph{Disassembly} translates the machine code of a binary back into assembly instructions, one by one. \emph{Decompilation} goes further by reconstructing the program in a high-level language, such as C. Figure~\ref{fig:disasm_decomp} shows the decompiled code for a function that sums the elements of an array, compiled for x86-64. 

\input{figures/fig_disasm_decomp}

On x86-64, even disassembly can be non-trivial. Instructions vary in length, and data can be mixed with code, so the disassembler must determine which bytes encode instructions and where each instruction begins. This cannot be done exactly for arbitrary binaries, yet on compiler-generated code, modern disassemblers recover nearly all instructions correctly~\cite{andriesse2016}.
Even when correct, the disassembled code remains close to machine language, describing the program in terms of the processor rather than of the source. For example, variables are kept in registers instead of having names, and a \texttt{for} loop is reduced to a conditional jump back to an earlier instruction.

A decompiler takes this process a step further by reading a program written in machine language and translating it into an equivalent program in
a high-level language~\cite{cifuentes1994}. It analyzes how values change and pass through registers and memory to identify variables and infer their types~\cite{retypd} and restructures jumps into loops and conditional statements~\cite{nativedecomp_semantics}. What the binary does not contain, however, cannot be recovered. For example, in Figure~\ref{fig:disasm_decomp}b, Ghidra~\cite{ghidra_git} manages to correctly rebuild the loop, but the variables receive generic names like \texttt{param\_1} and the array pointer is declared as an integer. As a result, the decompiled code, while keeping the correct semantics, is harder to read than the source and is not guaranteed to compile.

In WebAssembly, disassembly is exact by design. Code and data are stored in separate sections, each function body is prefixed with its size, and branches refer to enclosing blocks rather than to byte addresses~\cite{wasmspec}. Therefore, each function can be decoded with no doubt about where an instruction begins. As a result, tools such as \texttt{wasm2wat}~\cite{wabt} can translate a module into the \texttt{wat} text format, without committing any error.
On the other hand, the decompilers available for WebAssembly are considerably less mature than their counterpart for native binaries; we will discuss this in more detail in Section~\ref{sec:motivation}.

\subsection{Large Language Models for Decompilation}
\label{subsec:bg-llm}

Having been trained on large amounts of code, Large Language Models (LLMs) can relate low-level instruction patterns to the source constructs that typically produce them. 
As a result, they are often capable of suggesting names and types that a static decompiler cannot infer from the assembly code. For this reason, recent studies have employed LLMs for decompilation, either to translate low-level code directly into C~\cite{llm4decompile,wadec} or to refine the output of a traditional decompiler~\cite{llm4decompile, llm_decompilation_survey}. An LLM can also act as a \emph{coding agent}, which operates in a loop, edits and runs code, and observes the results~\cite{agentic_ai}, and can therefore help develop the decompilation tools themselves, as in Kuna~\cite{kuna} and in this work.

A known limitation of LLMs is \emph{hallucination}, defined as ``generated content that is nonsensical or unfaithful to the provided source content''~\cite{hallucination_survey}. In decompilation, this can lead to code that appears correct but is semantically wrong, i.e., it does not exhibit the same behavior as the original program.

%% file: figures/fig_disasm_decomp.tex
\begin{figure}[t]
\centering
\begin{minipage}{\linewidth}
\begin{Verbatim}[fontsize=\scriptsize,commandchars=\\\{\}]
int sum(\textcolor{fix}{int *values}, int count) \{
    int total = 0;
    for (int i = 0; i < count; i++)
        total += \textcolor{fix}{values[i]};
    return total;
\}
\end{Verbatim}
\centering\footnotesize (a) Original source

\vspace{0.6em}
\begin{Verbatim}[fontsize=\scriptsize,commandchars=\\\{\}]
int sum(\textcolor{artifact}{long param_1},uint param_2) \{
  int iVar1;
  ulong uVar2;

  if (0 < (int)param_2) \{
    uVar2 = 0; iVar1 = 0;
    do \{
      iVar1 = iVar1 + \textcolor{artifact}{*(int *)(param_1 + uVar2 * 4)};
      uVar2 = uVar2 + 1;
    \} while (param_2 != uVar2);
    return iVar1;
  \} return 0; \}
\end{Verbatim}
\centering\footnotesize (b) Ghidra's output
\end{minipage}
\caption{A function that sums the elements of an array (a), compiled for x86-64 with \texttt{clang -O1} and decompiled with Ghidra 12.0 (b). The array, highlighted in blue in the source, becomes an integer parameter and pointer arithmetic in Ghidra's output, highlighted in red.}
\label{fig:disasm_decomp}
\end{figure}

%% file: sections/motivation.tex
\section{Difficulties in WebAssembly Decompilation}
\label{sec:motivation}
The tools currently available for the analysis of WebAssembly are limited and leave most of the work of understanding a module to the analyst. Most of these tools stop at disassembly, or translate the module into C instruction by instruction.
The few existing decompilers are either third-party plugins or commercial products such as JEB~\cite{jeb} (research prototypes are discussed in Section~\ref{sec:related}). We examine them on a simple Hello World program and discuss their limitations.

Browsers like Google Chrome show a ``human-readable'' format when inspecting a Wasm module: the so-called \texttt{wat} format (WebAssembly text format) discussed in Section~\ref{subsec:bg-wasm}, which allows inspection of the module's sections and functions. This textual representation can be obtained using \texttt{wasm2wat}, a tool in WABT (the WebAssembly Binary Toolkit~\cite{wabt}), the official open-source suite of the WebAssembly project for inspecting Wasm modules. To show what this representation contains, we compiled a Hello World program in C with Emscripten 5.0.7~\cite{emcc_git} without optimizations into a standalone module and converted it using \texttt{wasm2wat}. The resulting \texttt{wat} file is 5{,}407 lines long and defines 55 functions, but only one of them, \texttt{main}, corresponds to the program, and it takes 23 lines (Figure~\ref{fig:main_wasm2c}a). The other 54 come from the C library and the runtime support that Emscripten links statically into the module (Section~\ref{subsec:bg-emscripten}). Moreover, the module contains no function names, so \texttt{main} appears only as function number 5, indistinguishable from the others. 

WABT also provides \texttt{wasm2c}, which translates a module into C. Applied to the same module, it produces a C file of 7{,}046 lines, about 1{,}500 of which are support code needed to compile and run the module. The rest are the same 55 functions, translated instruction by instruction into statements that operate on temporary variables (Figure~\ref{fig:main_wasm2c}b). The translation preserves the module's semantics, but it does not make the code any easier to understand. Every stack operation of the original becomes an assignment, and memory is still accessed through numeric addresses.

\input{figures/fig_wasm2wat_wasm2c}

The frameworks that analysts use for native binaries offer only partial support for WebAssembly. IDA Pro has included a Wasm disassembler since version 9.0~\cite{ida9}, but its decompiler does not yet support the format. Ghidra~\cite{ghidra_git} supports neither, and can decompile Wasm modules only through a community plugin~\cite{ghidrawasm_github}, the same one we use in our pipeline (Section~\ref{subsec:decompilation}). JEB~\cite{jeb} includes a WebAssembly decompiler, but only under a commercial license, so we did not include it in our evaluation. 

Among these tools, the Ghidra plugin comes closest to readable code.  However, several limitations remain. 
The plugin does not distinguish the program's functions from those of the C library and the runtime, so the analyst has no indication of where the code of interest lies, and library routines such as \texttt{printf} appear as ordinary decompiled functions that must be identified manually. Data in linear memory is accessed by its address; for instance, a call that prints a string receives a numeric offset as its argument, and the analyst must manually look up the data segment to find it. Calls to variadic functions, i.e., functions that can take a variable number of arguments such as \texttt{printf}, show only the address of the buffer through which Emscripten passes the extra arguments (Figure~\ref{fig:plugin}). Finally, the output is not valid C. It contains decompiler artifacts such as Ghidra’s own type names and an \texttt{export::} prefix on exported functions, so it cannot be recompiled to check what it computes. Even after adding the \texttt{\#include} lines of the original source and removing that prefix, only 14.1\% of the outputs in our dataset compile, and 13.8\% pass the functional tests (Section~\ref{subsec:res-exec}). 

These limitations motivate extending and improving Ghidra's plugin (Section~\ref{subsec:decompilation}) and, more generally, the static stage of our pipeline, as well as the use of a language model (Section~\ref{subsec:llm}). The text of a string literal, the arguments of a variadic call, and the declarations needed to compile the output can be derived from the module itself, so the static stage can recover them without querying a language model. Rather than directly asking a model to retrieve this information, we used a coding agent to develop static tools that recover it deterministically. We do not address the separation between program and library code, which our pipeline avoids by keeping the function names (Section~\ref{subsec:compilation}). Other information, such as variable names and data types, is absent from the module unless it carries debug information, and no static analysis can recover it (Figure~\ref{fig:lost_info}). This is the gap that a language model may fill, and the rest of this paper measures how much it does so and at what cost to correctness.

%% file: figures/fig_wasm2wat_wasm2c.tex
\begin{figure*}
\centering
\begin{minipage}[t]{0.36\linewidth}
\begin{Verbatim}[fontsize=\scriptsize,commandchars=\\\{\}]
(func (;5;) (type 9) (result i32)
  (local i32 i32)

  global.get 0
  i32.const 16
  i32.sub
  ...
  \textcolor{fix}{i32.const 65604}
  i32.const 0
  \textcolor{fix}{call 11}

  ...
  local.get 0
  i32.const 16
  i32.add
  global.set 0
  ...
  return)
\end{Verbatim}
\end{minipage}\hfill\vrule\hfill
\begin{minipage}[t]{0.58\linewidth}
\begin{Verbatim}[fontsize=\scriptsize,commandchars=\\\{\}]
u32 w2c_hello__world_f5(w2c_hello__world* instance) \{
  u32 var_l0 = 0, var_l1 = 0;
  FUNC_PROLOGUE;
  u32 var_i0, var_i1;
  var_i0 = instance->w2c_g0;
  var_i1 = 16u;
  var_i0 -= var_i1;
  ...
  \textcolor{fix}{var_i0 = 65604u;}
  var_i1 = 0u;
  \textcolor{fix}{var_i0 = w2c_hello__world_f11(instance,}
                                \textcolor{fix}{var_i0, var_i1);}
  ...
  var_i0 = var_l0;
  var_i1 = 16u;
  var_i0 += var_i1;
  instance->w2c_g0 = var_i0;
  ...
  return var_i0;
\}
\end{Verbatim}
\end{minipage}

\vspace{0.5em}
\begin{minipage}[t]{0.36\linewidth}\centering\footnotesize (a) \texttt{wasm2wat}\end{minipage}\hfill
\begin{minipage}[t]{0.58\linewidth}\centering\footnotesize (b) \texttt{wasm2c}\end{minipage}
\caption{The \texttt{main} function of a Hello World program, as produced by \texttt{wasm2wat} (a) and \texttt{wasm2c} (b) from the same module. The module contains no function names: \texttt{main} is function 5, and \texttt{printf} is function 11. Only the highlighted lines correspond to the source: they pass the address of the string \texttt{"Hello, World!\textbackslash{}n"} in linear memory (\texttt{65604}) to \texttt{printf}. The remaining instructions allocate and release the stack frame and set the return value, and dots mark omitted lines.}
\label{fig:main_wasm2c}
\end{figure*}

%% file: sections/related_work.tex
\section{Related Work}
\label{sec:related}

This section reviews static and learning-based approaches to decompile WebAssembly, the use of LLMs on native binaries, and the evaluation of decompiled code, and explains how our work differs from these approaches. A recent literature review~\cite{llm_decompilation_survey} provides a particularly useful taxonomy of LLM-driven decompilation pipelines, dividing them into three broad classes: (i) end-to-end approaches that generate source code directly from binary or assembly, (ii) refinement-based approaches that use an LLM to improve the output of a traditional decompiler, and (iii) hybrid approaches that combine generation with compilation and testing, commonly employing a feedback loop where the LLM uses compiler or test output to iteratively repair the generated code until it satisfies the chosen correctness criteria.

\subsection{WebAssembly Decompilation}
\label{subsec:related-wasmdec}
Some approaches in the literature explore the use of LLMs for Wasm decompilation. WaDec~\cite{wadec} fine-tunes CodeLlama-7b on a dataset of 110,091 pairs of \texttt{wat} and C snippets. The main idea is that a whole \texttt{wat} function is too large to be handled by a model in a single pass, so functions are sliced along loop boundaries into snippets containing at most one loop each, which are decompiled independently and later reassembled. To keep names consistent across snippets, variables are named by their offset in the \texttt{wat} function, so the model produces names like \texttt{local\_36} rather than meaningful identifiers. The authors report a code inflation rate of 3.34\% (compared with 116.94\% for Ghidra and 964.84\% for \texttt{wasm2c}), a recompilability rate of 52.11\%, a re-execution rate of 43.55\%, and an output consistency of 27.15\%, compared with roughly 0.9\% for Ghidra on all three metrics.
\texttt{wasm2c} is excluded from these metrics because of its code bloat, although a later study reports that its output reproduces the behavior of all 1{,}000 programs tested~\cite{wasm_decomp_study}. Finally, the gap between the recompilability rate and the output consistency shows that code that recompiles does not necessarily reproduce the original behavior, which is why our evaluation relies on executing the recovered code.

StackSight~\cite{stacksight} is closer to our setting because it does not train a model but, instead, it combines general-purpose LLMs with static analysis. A static analyzer annotates the \texttt{wat} code with the state of the virtual stack after each operation, and chain-of-thought prompting then guides the model towards readable C++. Its evaluation is also based on execution, on the C++ splits of HumanEval-X and MBXP, which derive from the same benchmarks as our dataset. In its best configuration, based on GPT-4, 36.5\% and 59.6\% of the outputs compile and pass their tests on the two benchmarks, and a user study with 15 participants shows that the output helps developers understand the code. 

A more recent approach is NotDec~\cite{notdec}, which follows a traditional static analysis pipeline rather than relying on a learning model. The tool lifts the Wasm bytecode into an intermediate representation and applies Retypd~\cite{retypd} to recover higher-level types, including pointers and user-defined structures. The authors report a 100\% recompilation rate on a dataset of 5,241 small C programs, while a more scalable intra-procedural variant recovers 85.33\% of struct member accesses on larger real-world programs, compared with 9.24\% for Ghidra. However, the evaluation focuses on recompilability, code conciseness, and type recovery, and the larger binaries cannot be executed in the form used by the authors, so it does not verify that the generated code reproduces the original behavior.

Types can also be recovered with a learning model. SnowWhite~\cite{findind_the_dwarf} trains a sequence-to-sequence model on 6.3 million type samples from 300{,}905 Wasm object files to predict the high-level types of parameters and return values, and its first prediction is an exact match in 44.5\% and 57.7\% of the cases, respectively. However, it predicts only the function's signature and does not produce decompiled code.

To the best of our knowledge, no prior work has evaluated an LLM as a refinement step on top of a WebAssembly decompiler. WaDec and StackSight are end-to-end approaches, which give the model the \texttt{wat} text, leaving to it the task of reconstructing what the function computes, while NotDec does not use a language model and SnowWhite only recovers types. Instead, we give the model the output of the static stage, in which the control flow, strings, and variadic calls have already been recovered, so it can focus on information it can infer from the context. We then execute the recovered code to measure whether the model preserves the function's original behavior.

\subsection{LLM-Based Decompilation on Native Binaries}
\label{subsec:related-llmdec_native}
The use of LLMs for decompilation has received considerable attention beyond WebAssembly. One of the most representative works is LLM4Decompile~\cite{llm4decompile}, which treats decompilation as an end-to-end translation task from assembly to high-level source code and also fine-tunes a second set of models, LLM4Decompile-Ref, to refine Ghidra's output. 

Among refinement-based approaches, we find DeGPT~\cite{degpt}, which prompts an LLM to simplify Ghidra's output, rename its variables, and add comments, while checking whether the changes preserve the original function's behavior. Its evaluation reports a 24.4\% reduction in the estimated effort required to understand decompiled code. Other works, such as ReSym~\cite{resym}, focus on recovering names and types that a static decompiler cannot, which is also one of the goals of our work (Section~\ref{subsec:res-readability}). Among hybrid approaches, DecLLM~\cite{decllm} iteratively repairs decompiled code using compilation errors and runtime feedback to produce recompilable code. Its evaluation reports a recompilation success rate of up to around 70\% on outputs that previously failed to compile.

A different approach uses an LLM to build the tool rather than to process each program. Kuna~\cite{kuna} is an experimental decompiler, originally ported from Ghidra, whose code was almost entirely written by an LLM, and at the time of writing it ranks ahead of Hex-Rays on most datasets of the DecBench benchmark~\cite{decbench2026}. 

In our work, we adopt the refinement and feedback settings described above and compare them on the same inputs, so that the differences depend only on the feedback the model receives. We also use an LLM to build the tools, as in Kuna, and we compare this choice with applying our refinement model directly to Ghidra's original output (Section~\ref{sec:results}).

\subsection{Evaluation of Decompiled Code}
\label{subsec:related-evaluation}
The review by Wang et al.~\cite{llm_decompilation_survey} also provides a clear overview of the evaluation problem, distinguishing execution-based correctness from structural similarity and readability. This is especially important for decompilation, where the result can look very similar to the original source yet be semantically incorrect, or differ substantially in syntax while preserving the same behavior.
On WebAssembly, Wu et al.~\cite{wasm_decomp_study} evaluate \texttt{wasm2c}, \texttt{w2c2}, and \texttt{wasm-decompile} (a tool of WABT~\cite{wabt} that was recently removed \cite{wabt_remove_decompile}) along these three dimensions, but they do not consider LLMs.

Liu et al.~\cite{liu_recompile_more} show that recompilability and re-executability, the metrics by which LLM-based decompilers are usually judged, can reward incorrect outputs. On real-world functions, refinement with LLM4Decompile raises the build rate of Ghidra's output from 75\% to 90\%, while the share of functions that keep the behavior of the original falls from 74\% to 62\%, and across several systems, 4.9\% of the outputs that pass all the tests of their benchmark still differ from the original on other inputs. We observe the same pattern on Wasm, where a single refinement pass raises the share of outputs that compile but lowers the share that pass the tests (Section~\ref{subsec:res-exec}). The same limitation applies to our evaluation, since a function that passes its tests may still behave differently on other inputs.

DecompileBench~\cite{decompilebench} evaluates six industrial decompilers and six LLM-based approaches on recompilation and runtime behavior, and uses an LLM as a judge to assess readability. It finds that LLM-based methods produce code that is easier to understand than that of commercial tools, but that preserves the original functionality considerably less often. Since LLM judges are not yet completely reliable~\cite{crupi_llm_judge}, we use execution wherever it is possible, and we rely on the semantic judge only for outputs that cannot be executed (Section~\ref{subsec:evaluation}).

DecBench~\cite{decbench2026} measures how closely decompilers and LLMs recover the exact source code, comparing three metrics: the control-flow graph, the variable types, and the recompiled instructions of each function with those of the original. A perfect score on these metrics neither implies nor is required for correct behavior, so we use them only for comparison (Section~\ref{subsec:evaluation}).

%% file: sections/methodology.tex
\section{Methodology}
\label{sec:methodology}

Figure~\ref{fig:pipeline} shows the pipeline we use to study the role of LLMs in WebAssembly decompilation, together with its evaluation. Each C function is compiled to a Wasm module with Emscripten at four optimization levels, decompiled with Ghidra, and then processed by a static cleaner that turns the decompiled output into standard C using only information contained in the module. Up to this point, the pipeline is fully deterministic, and its output serves as both the baseline for our evaluation and the input to the language model. We refer to the steps from decompilation to the static cleaner as the \emph{static stage}. Its tools were developed with a coding agent (Section~\ref{subsec:decompilation}), but they use no model at runtime. On top of the static stage, we compare three configurations of the language model: a single refinement pass, a feedback loop that returns compiler errors to the model, and a feedback loop that also returns the test suite when the recovered code builds but fails the tests. 

\input{figures/fig_pipeline}

\subsection{Compilation}
\label{subsec:compilation}
Each function is compiled to WebAssembly with Emscripten~\cite{emcc_git} at different optimization levels in two separate steps. The first step compiles the source file containing the function and its dependencies into an object file at the chosen optimization level \texttt{-Ox}.
The second step links the object file into a WebAssembly module,
exporting only the function under test and
preserving function names in the module's name section (so that library calls remain recognizable in the decompiled code).

The two steps are kept separate to control where the optimization takes place. If a module compiled at \texttt{-O2} or \texttt{-O3} were also linked at that level, Binaryen would optimize it as a whole (Section~\ref{subsec:bg-emscripten}). At that point, the module contains not only the function under test but also the library functions it calls. For instance, if the function under test is the only caller of \texttt{malloc}, Binaryen may embed the body of \texttt{malloc} into it and remove the call, so the resulting decompiled function will look very different from the original code. This happens only because our modules contain a single user function, but in a real program, a routine such as \texttt{malloc} is called from many places and would not be inlined. We therefore compile with \texttt{-Ox} and link with \texttt{-O0}.

\subsection{Decompilation}
\label{subsec:decompilation}
We decompile each module with Ghidra \cite{ghidra_git}
extended with a community plugin \cite{ghidrawasm_github} to support WebAssembly decompilation. Ghidra's output is processed to
keep only the functions defined in the original source file, that is, the function under test and any helper function it calls, discarding the library and runtime code that Emscripten links to the module.

The original plugin recovers the structure of each function, but several constructs that are common in compiled C remain opaque in its output. We extended it with a coding agent to address the limitations that most affect readability and recompilability. All changes use only information contained in the module:

\begin{itemize}
  \item \textbf{Variadic calls.} Emscripten passes the extra arguments of functions such as \texttt{printf} through a buffer on the stack, so the original plugin shows these calls with the format string followed by a pointer to that buffer. The extended plugin reads the format string and reconstructs the call with its actual arguments.
    \item \textbf{Constant data.} The original plugin shows string literals and constant initializers as references to their address in memory. The extended plugin shows their values where they are used.
  \item \textbf{Global variables.} Variables stored in memory receive a type, derived from the instructions that access them, and a name indicating whether they are initialized.
  \item \textbf{Calls and return types.} Indirect calls through a constant index into the function table become direct calls, and return values receive concrete integer types instead of Ghidra's placeholder types.
\end{itemize}

Figure~\ref{fig:plugin} shows the effect of the first two changes on a call to \texttt{printf}.

\input{figures/fig_plugin}

To extend and improve the plugin, we used a coding agent. This was not done in a single request but through an iterative, lengthy process that lasted throughout the first stages of our research. After deciding which limitations to address, we let the agent work on them while it tested its progress against C functions outside our dataset. We manually inspected its outputs as the work progressed and made adjustments until the decompiled code met our expectations.

\subsection{Static Cleaner}
\label{subsec:cleaner}

Ghidra's output is not valid C, since it contains several decompiler artifacts. For instance, functions exported by the module carry an \texttt{export::} prefix, variables are declared with Ghidra's own type names such as \texttt{undefined4}, some WebAssembly instructions appear as calls to functions that do not exist in C, and library functions keep the internal names given by Emscripten. To obtain a baseline that can be compiled and tested, we add a second static step to the pipeline, which we call the static cleaner and which was developed by the coding agent too, following the same process as for the plugin. 

The cleaner applies a fixed set of transformations that do not alter the decompiled function's logic. These transformations fall into two groups. The first supplies the declarations required for compilation: type definitions that map Ghidra's type names to standard C types, C implementations of the pseudo-functions through which Ghidra represents certain WebAssembly instructions, the standard library headers, and prototypes for all decompiled functions. The second group replaces names and references that are specific to the WebAssembly module with their C equivalents. In particular, library functions appear under the internal names used by Emscripten's C library, such as \texttt{emscripten\_builtin\_malloc}, and are renamed to their standard names, such as \texttt{malloc}. Moreover, function pointers appear as integer indices into the module's function table, and are replaced with the names of the functions at those indices. At runtime, all transformations rely exclusively on information contained in the module, without access to the original source code.

\input{figures/fig_cleaner}

Figure~\ref{fig:cleaner} shows an example from our dataset. 
The example also illustrates how the cleaner handles global data. The function writes into a static buffer, which Ghidra names \texttt{DAT\_ram\_00010d98}, and then returns the same buffer by its numeric address, \texttt{0x10d98}. If the cleaner declared the buffer as an ordinary C variable, the compiler would place it at an address of its own choosing, \texttt{sprintf} would write the value there, and the function would return the address \texttt{0x10d98}, where nothing has been written. The cleaner, therefore, defines the symbol as the memory located at its original address, \texttt{0x10d98}, so that the name and the numeric address refer to the same buffer, as they do in the original module. After this step, the code compiles and passes all its tests. 
Together with Ghidra and our extended plugin, the cleaner forms the static stage of the pipeline.

\subsection{LLM Configurations}
\label{subsec:llm}

Following the taxonomy of LLM-based decompilation proposed by Wang et al.~\cite{llm_decompilation_survey}, our configurations fall into the refinement-based and hybrid classes: the model does not translate the binary from scratch but instead improves the output of a conventional decompiler (in our case, the static stage), mirroring the refinement setting of LLM4Decompile-Ref~\cite{llm4decompile}, which refines Ghidra's output, and of DecompileBench~\cite{decompilebench}, which refines Hex-Rays output.

To refine the output of the static stage, we use an LLM (Section~\ref{subsec:dataset}). The model receives the output of the static cleaner for a single function, compiled at a single optimization level, and is asked to repair the artifacts that remain in the code and to make it more readable, without changing what it computes. The prompt allows the model to add missing headers, replace Ghidra's type names with standard C types, fix syntactic errors, assign pointer or array types to variables that the code clearly uses as such, and rename parameters and local variables to match their values. It forbids renaming functions or changing their parameters, writing the body of functions that are not present in the input, adding or removing logic, altering constants, operations, or their order. The prompt also specifies that the result is not required to compile, so whatever it cannot resolve without guessing must be left unchanged and marked as unresolved. This is to avoid imposing compilation as a hard constraint on the LLM, which would otherwise encourage it to introduce speculative changes or hallucinated code solely to produce a compilable output. The complete prompt is reported in Appendix~\ref{app:prompt}.

As mentioned before, we explore the use of LLMs in three different configurations, which share the aforementioned prompt and differ only in the feedback the model receives after each round: 

\begin{LaTeXdescription}
\item[Single refinement.] The model is called once, and its answer is the final output. This corresponds to the refinement-based approaches discussed above.
\item[Compiler-feedback loop.] After each round, the recovered code is compiled and linked with the test program. If either step fails, or if the linker reports that the recovered function's signature differs from the one the test program expects, the model receives the compiler and linker messages, truncated to 2{,}000 characters, and tries again. The loop stops as soon as the code builds, and the model never learns whether the code passes the tests. Compiler feedback is the core of recompilation-oriented repair loops such as DecLLM~\cite{decllm} and relies solely on information always available to an analyst. Liu et al.~\cite{liu_recompile_more} show that gains in recompilability do not necessarily translate into behavioral fidelity, and can coincide with a decline in it; comparing the two feedback loops allows us to measure this gap.
\item[Test-feedback loop.] Build failures are handled as in the compiler-feedback loop configuration. When the code builds but fails the tests, the model receives the test program, the first failed assertion, and the value the function returned in that call. The loop stops when the tests pass, and the final output is the best round. Code that passes the tests is preferred to code that only builds, which in turn is preferred to code that only compiles. Since it relies on the tests of the original program, this configuration is not available to an analyst facing an unknown module. Because the model sees the tests, it could adapt the code to them; we therefore use it as an upper bound on what feedback can achieve within three rounds.
\end{LaTeXdescription}

\noindent Both feedback loops are limited to three rounds to keep the number of model calls manageable. Section~\ref{subsec:res-rounds} reports how many samples reach the goal in each round.

\noindent The first round is shared across the three configurations: the model is queried once for each input, and its answer serves as the output of the single-refinement configuration and as the starting point for both feedback loops. Differences between the configurations, therefore, depend only on the feedback they receive, and not on the variability of the model's answers. Moreover, the static cleaner often produces exactly the same code for different optimization levels of a function, for instance, because \texttt{-O2} and \texttt{-O3} yield the same module for most functions. In these cases, the model receives the same input, so it is queried only once, and its answer is reused for all the samples that share it.

\subsection{Assessment of the Quality of Decompilation}
\label{subsec:evaluation}
Our evaluation follows the structure described by Wang et al.~\cite{llm_decompilation_survey} (Section~\ref{subsec:related-evaluation}): each recovered function is recompiled and executed against the original function's test program, thereby measuring whether it recompiles and whether it passes the tests, which LLM4Decompile~\cite{llm4decompile} calls re-executability. Outputs that do not build, and therefore cannot be executed, are evaluated by an LLM-based semantic judge, and a second judge rates the readability of the recovered code on a subset of the samples. The static stage and the three configurations are evaluated in the same way.

\textbf{Recompilation and execution.} Each recovered function is compiled with Emscripten, linked with the test suite of the original function and with the module's data segments, which the static cleaner's definitions refer to (Section~\ref{subsec:cleaner}), and executed on Wasmtime. The recovered code compiles in \emph{strict} mode if it compiles under clang's default rules, and in \emph{permissive} mode if it does so once implicit conversions between integers and pointers, and between incompatible pointer types, are allowed. Unless stated otherwise, we say that the code \emph{compiles} when it compiles in permissive mode. Recent versions of clang reject these conversions by default, but in WebAssembly, they are exact because pointers are 32-bit integers, and Ghidra's output relies on them frequently. The code \emph{links} if every symbol between the recovered code and the test program is resolved, and it \emph{passes} if the program terminates successfully, meaning that all assertions in the test suite pass. Passing the tests shows that the recovered function exhibits the same behavior as the original on the inputs tested, not on every input~\cite{liu_recompile_more}.

We do not rely on similarity metrics such as BLEU~\cite{bleu} or CodeBLEU~\cite{codebleu}, which measure how closely the recovered code resembles the original source rather than whether it shows the same behavior. Code can be very similar to the original and still be incorrect, and vice versa. Since each function comes with its tests, we measure behavior directly. For reference, we also report the three metrics of DecBench~\cite{decbench2026}, adapted to WebAssembly, in Appendix~\ref{app:decbench}.

To relate our baseline to previous evaluations, we also evaluate Ghidra's output without the static cleaner, adding only the \texttt{\#include} lines of the original source, as in LLM4Decompile~\cite{llm4decompile}. We also remove the \texttt{export::} prefix, which is not valid C and would prevent every function from compiling, and which does not appear in Ghidra's output for native binaries. We perform this evaluation twice, once with the original plugin, whose output we use exactly as Ghidra prints it, and once with our extended plugin, so that the difference between the two measures the contribution of our changes. We also feed the output of the original plugin into the three LLM configurations, using the same prompt, rounds, tests, and semantic judge, to measure the contributions of the extended plugin and the cleaner.

\textbf{Semantic judge.} Outputs that do not compile or link cannot be tested, but counting them as failures would penalize outputs that are semantically correct but contain small syntax or linking issues. Since decompilation is intended to aid code understanding, we evaluate these samples using an LLM-based semantic judge. The judge receives the original source of the function, including its declarations and helper functions, together with the recovered code, and decides whether the two behave in the same way. The prompt instructs the judge to ignore differences that do not affect behavior, such as names, code style, casts, or missing headers, and to understand what the code computes rather than relying on its resemblance to the original. The judge answers \emph{same} or \emph{different}, with a short justification. If a sample builds but fails the tests, it is not judged, since the tests already show that its behavior differs from the original. For each system, we report the share of samples that either pass the tests or do not build and are judged \emph{same}.

As a judge, we use a model from a different family than the one used for recovery, so that the judge does not assess code generated by the same model. As for the recovery model, identical recovered code is judged only once.

\textbf{Readability judge.} Recovering the behavior of a function is only part of what makes decompiled code useful, since the analyst also needs to read it and understand it. As manual evaluation does not scale, readability is increasingly assessed with an LLM as a judge~\cite{llm_decompilation_survey}; DecompileBench~\cite{decompilebench} adopts this approach and reports substantial agreement between its judge and two human experts. Wang et al.~\cite{llm_decompilation_survey} observe that such judges focus mainly on variable naming and logical clarity. We therefore ask the judge, which is the same model as the semantic judge, to rate, from 1 (poor) to 5 (as good as the original), the names of parameters, variables, and helper functions, as well as the clarity of the control flow. We add the types since replacing Ghidra's placeholder types is one of the tasks the model is asked to perform, and we also add an overall readability score. As in DecompileBench, the judge receives the original source as a reference, together with the recovered code, and is instructed not to assess correctness. Judging every output of every system would require many judgments, so we judge each function at a randomly selected optimization level. The same samples are judged for the static stage and for each configuration. For each system, we report the mean score on each criterion, and for each configuration, its improvement over the static stage, computed on the same samples.
Unlike DecompileBench, we did not validate the readability judge against human evaluators, so its scores are better read as a comparison between systems than as absolute measures.

%% file: figures/fig_pipeline.tex
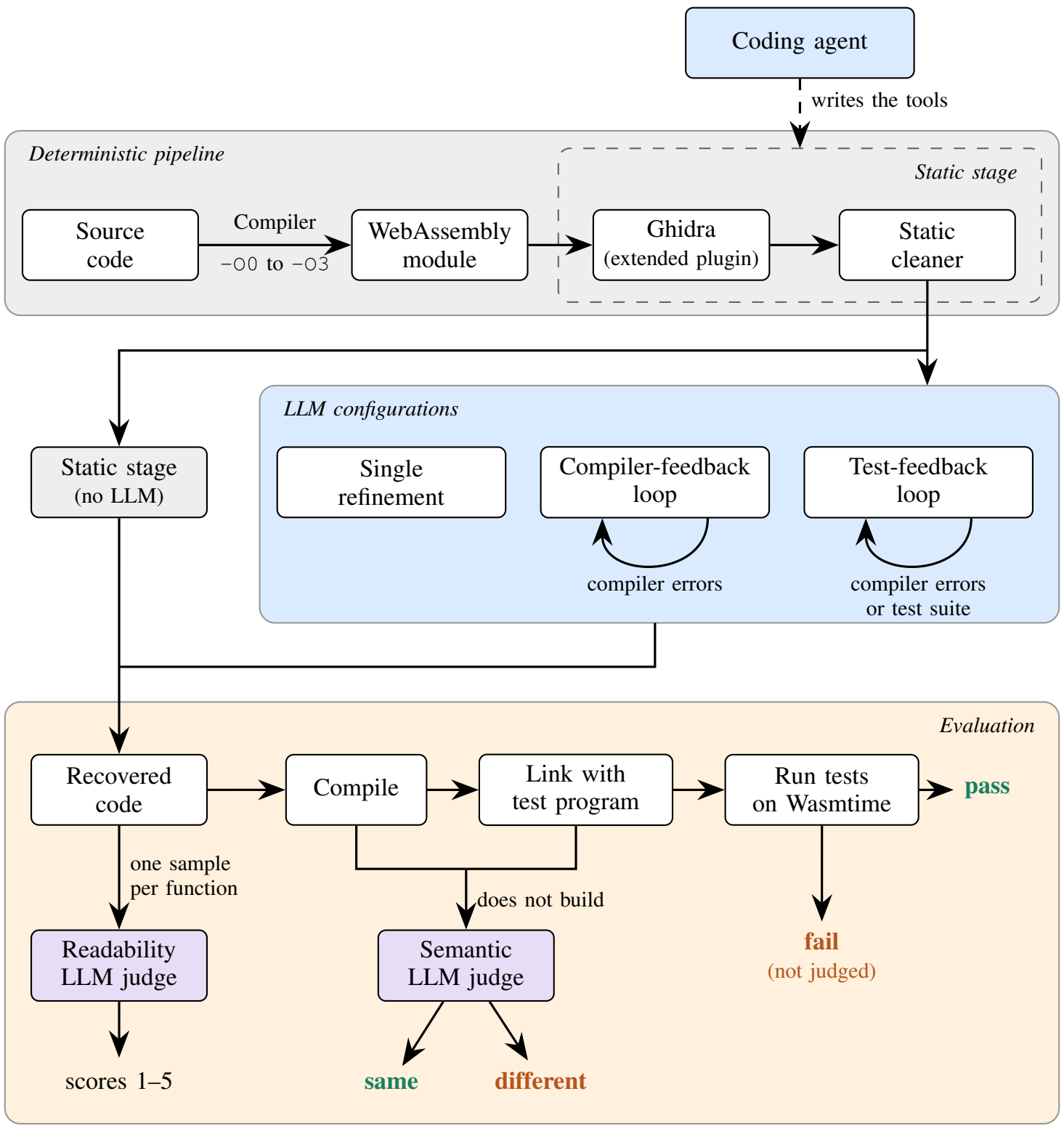
\begin{figure*}[tbp]
\centering
\definecolor{pipeband}{HTML}{EEEEEE}
\definecolor{llmband}{HTML}{DBEBFF}
\definecolor{evalband}{HTML}{FFF1DD}
\definecolor{judgefill}{HTML}{E8DDF7}
\definecolor{good}{HTML}{1B7F5F}
\definecolor{bad}{HTML}{B5541C}
\begin{tikzpicture}[scale=0.8, transform shape, x=1mm, y=1mm, font=\footnotesize,
  box/.style={draw, rounded corners=2pt, align=center, minimum height=8mm, fill=white},
  band/.style={rounded corners=4pt, draw=black!40},
  title/.style={anchor=north west, font=\scriptsize\itshape},
  outcome/.style={align=center, font=\footnotesize\bfseries},
  flow/.style={-{Stealth[length=2.5mm]}, semithick}]

  \draw[band, fill=pipeband] (0,-8) rectangle (120,13);
  \node[title] at (1.5,12.5) {Deterministic pipeline};
  \draw[rounded corners=3pt, dashed, draw=black!60] (63,-6.5) rectangle (118,11);
  \node[anchor=north east, font=\scriptsize\itshape] at (116.5,10.5) {Static stage};
  \node[box, minimum width=20mm] (src) at (12,0) {Source\\code};
  \node[box, minimum width=20mm] (wasm) at (49.5,0) {WebAssembly\\module};
  \node[box, minimum width=20mm] (ghidra) at (77,0) {Ghidra\\{\scriptsize(extended plugin)}};
  \node[box, minimum width=20mm] (cleaner) at (105,0) {Static\\cleaner};
  \draw[flow] (src) -- node[above, font=\scriptsize] {Compiler} node[below, font=\scriptsize] {\texttt{-O0} to \texttt{-O3}} (wasm);
  \draw[flow] (wasm) -- (ghidra);
  \draw[flow] (ghidra) -- (cleaner);

  \node[box, minimum width=26mm, fill=llmband] (agent) at (90.5,23) {Coding agent};
  \draw[flow, dashed] (agent) -- node[pos=0.3, right, font=\scriptsize] {writes the tools} (90.5,11);

  \node[box, minimum width=20mm, fill=pipeband] (static) at (13,-27) {Static stage\\{\scriptsize(no LLM)}};
  \draw[band, fill=llmband] (29,-16) rectangle (120,-43);
  \node[title] at (30.5,-16.5) {LLM configurations};
  \node[box, minimum width=26mm] (single) at (44,-27) {Single\\refinement};
  \node[box, minimum width=26mm] (compiler) at (74,-27) {Compiler-feedback\\loop};
  \node[box, minimum width=26mm] (test) at (104,-27) {Test-feedback\\loop};
  \draw[flow] (cleaner) -- (105,-16);
  \draw[flow] (105,-12) -| (static);
  \draw[flow] ([xshift=6mm]compiler.south) .. controls +(0,-7) and +(0,-7) .. node[below, font=\scriptsize] {compiler errors} ([xshift=-6mm]compiler.south);
  \draw[flow] ([xshift=6mm]test.south) .. controls +(0,-7) and +(0,-7) .. node[below, font=\scriptsize, align=center] {compiler errors\\or test suite} ([xshift=-6mm]test.south);

  \draw[band, fill=evalband] (0,-52) rectangle (120,-100);
  \node[title, anchor=north east] at (118.5,-52.5) {Evaluation};
  \node[box, minimum width=20mm] (code) at (13,-62) {Recovered\\code};
  \draw[semithick] (static) -- (13,-48);
  \draw[semithick] (74,-43) |- (13,-48);
  \draw[flow] (13,-48) -- (code);
  \node[box, minimum width=16mm] (compile) at (40,-62) {Compile};
  \node[box, minimum width=22mm] (link) at (65,-62) {Link with\\test program};
  \node[box, minimum width=22mm] (run) at (93,-62) {Run tests\\on Wasmtime};
  \node[outcome, text=good, anchor=west] (pass) at (108,-62) {pass};
  \draw[flow] (code) -- (compile);
  \draw[flow] (compile) -- (link);
  \draw[flow] (link) -- (run);
  \draw[flow] (run) -- (pass);
  \draw[flow] (run) -- (93,-77);
  \node[outcome, text=bad, anchor=north] at (93,-77) {fail\\{\scriptsize\mdseries (not judged)}};

  \node[box, minimum width=20mm, fill=judgefill] (semantic) at (52.5,-82) {Semantic\\LLM judge};
  \draw[semithick] (compile.south) |- (52.5,-71);
  \draw[semithick] (link.south) |- (52.5,-71);
  \draw[flow] (52.5,-71) -- node[right, font=\scriptsize] {does not build} (semantic);
  \node[outcome, text=good, anchor=base] (same) at (44,-96) {same};
  \node[outcome, text=bad, anchor=base] (different) at (61,-96) {different};
  \draw[flow] (semantic) -- (same);
  \draw[flow] (semantic) -- (different);

  \node[box, minimum width=20mm, fill=judgefill] (readability) at (13,-82) {Readability\\LLM judge};
  \draw[flow] (code) -- node[right, font=\scriptsize, align=left] {one sample\\per function} (readability);
  \node[outcome, anchor=base, font=\footnotesize] at (13,-96) {scores 1--5};
  \draw[flow] (readability) -- (13,-92.5);
\end{tikzpicture}
\caption{Overview of the pipeline and of the evaluation.}
\label{fig:pipeline}
\end{figure*}

%% file: figures/fig_plugin.tex
\begin{figure*}
\centering
\begin{minipage}[t]{0.55\linewidth}
\begin{Verbatim}[fontsize=\scriptsize]
void func0(int a, int b) {
    printf("%d + %d = %d\n", a, b, a + b);
}
\end{Verbatim}
\centering\footnotesize (a) Original source

\vspace{1em}
\begin{Verbatim}[fontsize=\scriptsize,commandchars=\\\{\}]
void export::func0(int param1,int param2)
\{
  printf(\textcolor{fix}{"%d + %d = %d\textbackslash{}n"},\textcolor{fix}{param1,param2,param1 + param2});
  return;
\}
\end{Verbatim}
\centering\footnotesize (c) Extended plugin
\end{minipage}\hfill
\begin{minipage}[t]{0.43\linewidth}
\begin{Verbatim}[fontsize=\scriptsize,commandchars=\\\{\}]
void export::func0(int param1,int param2) \{
  int local_20;
  int local_1c;
  int local_18;
  int local_8;
  int local_4;

  \textcolor{artifact}{local_18 = param1 + param2;}
  \textcolor{artifact}{local_20 = param1;}
  \textcolor{artifact}{local_1c = param2;}
  local_8 = param2;
  local_4 = param1;
  printf(\textcolor{artifact}{s__d____d____d_ram_00010044},\textcolor{artifact}{&local_20});
  return; \}
\end{Verbatim}
\centering\footnotesize (b) Original plugin
\end{minipage}
\caption{A function compiled at \texttt{-O0} (a) and Ghidra's output for it with the original (b) and the extended (c) plugin. Red marks how the original plugin shows the format string and the arguments of \texttt{printf}, and blue marks how the extended plugin reconstructs the call.}
\label{fig:plugin}
\end{figure*}

%% file: figures/fig_cleaner.tex
\begin{figure*}
\centering
\begin{minipage}[t]{0.49\linewidth}
\begin{Verbatim}[fontsize=\scriptsize]
char* func0(const char* dt) {
    static char new_format[11];
    int year, month, day;
    sscanf(dt, "%d-%d-%d", &year, &month, &day);
    sprintf(new_format, "%02d-%02d-%d",
            day, month, year);
    return new_format;
}
\end{Verbatim}
\centering\footnotesize (a) Original source

\vspace{1em}
\begin{Verbatim}[fontsize=\scriptsize,commandchars=\\\{\}]
int \textcolor{artifact}{export::}func0(\textcolor{artifact}{undefined4} param1) \{
  int local_c;
  int local_8;
  int local_4;

  sscanf(param1,"%d-%d-%d",
         &local_4,&local_8,&local_c);
  \textcolor{artifact}{siprintf}(&\textcolor{artifact}{DAT_ram_00010d98},"%02d-%02d-%d",
           local_c,local_8,local_4);
  return 0x10d98; \}
\end{Verbatim}
\centering\footnotesize (b) Ghidra's output
\end{minipage}\hfill
\begin{minipage}[t]{0.47\linewidth}
\begin{Verbatim}[fontsize=\scriptsize,commandchars=\\\{\}]
\textcolor{fix}{#include <stdio.h>}
\textcolor{fix}{#include <stdlib.h>}
\textcolor{fix}{#include <string.h>}
\textcolor{fix}{#include <ctype.h>}
\textcolor{fix}{#include <stdint.h>}
\textcolor{fix}{#include <stdbool.h>}
\textcolor{fix}{#include <math.h>}

\textcolor{fix}{typedef int32_t undefined4;}
\textcolor{fix}{int func0(undefined4 param1);}
\textcolor{fix}{#define DAT_ram_00010d98 (*(int32_t *)0x10d98)}

int func0(undefined4 param1) \{
  int local_c;
  int local_8;
  int local_4;

  sscanf(param1,"%d-%d-%d",
         &local_4,&local_8,&local_c);
  \textcolor{fix}{sprintf}(&DAT_ram_00010d98,"%02d-%02d-%d",
          local_c,local_8,local_4);
  return 0x10d98; \}
\end{Verbatim}
\centering\footnotesize (c) After the static cleaner
\end{minipage}
\caption{A C function (a), Ghidra's output for it at \texttt{-O1} (b), and the same code after the static cleaner (c). Red marks the artifacts that prevent compilation, and blue marks the changes introduced by the cleaner.}
\label{fig:cleaner}
\end{figure*}

%% file: sections/results.tex
\section{Experimental Results}
\label{sec:results}
This section reports the experimental results according to the assessment criteria described in Section~\ref{subsec:evaluation}. Unless stated otherwise, percentages refer to the 4{,}524 samples of the dataset, which correspond to the 1{,}131 functions, each compiled at four optimization levels (\texttt{-O0}, \texttt{-O1}, \texttt{-O2} and \texttt{-O3}).

\subsection{Experimental Setup}
\label{subsec:dataset}
For our experiments, the choice of dataset depended mainly on the availability, for each sample, of a test suite that would allow us to verify whether the behavior of the recovered code remained the same as that of the original source code. Moreover, we looked for C functions that can be compiled into a separate module, decompiled, and evaluated in isolation. Ideally, the dataset would also be more recent than the training data of the language models we use, but none of the recent datasets we examined provides enough C functions that meet both requirements. The functions we use may therefore be part of the model's training data, but the model only sees the decompiled code, without the original names and often with a different structure, which makes a function harder to recognize, although constants or strings may still reveal it.
We therefore chose a dataset derived from HumanEval \cite{humaneval} and MBPP \cite{mbpp}, two benchmarks originally designed to evaluate code generation in Python. LLM4Decompile \cite{llm4decompile} translated the 164 HumanEval functions into C, including their tests, and used them to evaluate decompilation: the function is compiled, decompiled, and the recovered code is considered correct if it still passes the original tests. Decompile-Bench \cite{decompile_bench} extended this evaluation set with the 974 MBPP problems, translated to C in the same way, and released both as part of Decompile-Bench-Eval. Each of these 1{,}138 functions comes with a test program, a \texttt{main} function that calls the function to be tested on a set of inputs and checks the results with assertions. 
Although the benchmark was designed for x86 binaries, its functions can be compiled to WebAssembly without making any changes, with seven exceptions. Before decompiling, we verify that each compiled function behaves as expected. The object file of each function is linked with the function's test program at \texttt{-O0} and executed on the Wasmtime runtime \cite{wasmtime_git} as a standalone WASI module. Seven functions do not pass this check: four MBPP functions fail to compile, and three functions, one from HumanEval and two from MBPP, compile but fail their own tests once compiled to WebAssembly, at every optimization level. The remaining 1{,}131 functions, 163 from HumanEval and 968 from MBPP, compiled at four optimization levels, yield the 4{,}524 samples on which, unless stated otherwise, the results are computed. These functions are small, compiled one per module with their names preserved, and written in a single language for a single compiler, so our results may not transfer directly to larger, real-world, or obfuscated modules.

We use Emscripten 5.0.7~\cite{emcc_git} and Ghidra 12.0~\cite{ghidra_git}. To extend and improve the plugin, we used Claude Code~\cite{claude_code}, employing various models of the Claude family that changed as the work progressed (Sonnet 5, Fable 5, Opus 4.8, and Opus 5). For the static cleaner, we followed the same process as for the plugin, although the final iterations also involved 63 functions from our dataset, and excluding them reduces the share of samples that pass the tests only from 88.1\% to 87.7\% in the static stage. To refine the output of the static stage, we use gpt-oss-120b \cite{gptoss}, an open-weight reasoning model released by OpenAI, with temperature 0.1 and the default reasoning effort. We run it through two providers that serve the same weights, Ollama and Amazon Bedrock. We chose this model mainly for its low cost, given the number of model calls that our experiments require. To estimate how much our results depend on this choice, we also run Claude Opus 5.5 on the samples that the model fails to recover (Section~\ref{sec:discussion}). As a judge, we use Gemma~4 31B~\cite{gemma4}, an open-weight model from a different family than the one used for recovery. We run it at temperature 0 with its reasoning mode disabled.

\subsection{Recompilability and Test Pass Rate}
\label{subsec:res-exec}
Table~\ref{tab:levels} reports, for each system, the share of the 1{,}131 functions that pass the tests at each optimization level. The static stage remains stable at around 88\%, while the single-refinement and compiler-feedback loop configurations perform worse as optimization increases. The test-feedback loop achieves the highest pass rates, remaining above 96\% at all levels.

\input{tables/tab_levels}
Table~\ref{tab:exec} reports the same results over all 4{,}524 samples (i.e., the 1{,}131 functions at the four optimization levels), together with the share of samples that compile and link with the test program. With the original plugin, Ghidra's output passes the tests in only 13.8\% of the samples. Our extended plugin raises this share to 41.7\%, and the static cleaner to 88.1\%, with 92.4\% of its outputs linking with the test program. The remaining failures of the static stage are mostly outputs that do not build (343 samples), while 197 outputs build but fail the tests.

\input{tables/tab_exec}

All three configurations improve recompilability over the static stage, but not necessarily the test pass rate. The single-refinement configuration raises the share of outputs that compile in strict mode from 73.5\% to 92.9\%, but lowers the share of samples that pass the tests from 88.1\% to 84.7\%. With the compiler-feedback loop, 99.7\% of the outputs link with the test program, but only 88.8\% pass the tests, which is close to the static stage. The two feedback loops link the same number of outputs, but adding test feedback raises the share of samples that pass the tests from 88.8\% to 97.1\%.

Table~\ref{tab:repairs} compares each configuration with the static stage sample by sample to show how many samples change the outcome. The single-refinement configuration repairs 229 of the 540 samples on which the static stage fails, but breaks 382 of the 3{,}984 on which it passes. Its repairs concern mostly outputs that the static stage could not build (187 of 343), and only 42 of the 197 outputs that build but fail the tests. Its regressions grow with the optimization level, from 57 at \texttt{-O0} to 124 at \texttt{-O3}.
The compiler-feedback loop mainly increases the number of samples that build: it repairs 225 samples that the static stage could not build, but still only 43 of those that fail the tests, and breaks 234 samples, for a net gain of 34. The test-feedback loop acts on both sides: it repairs 146 of the 197 samples that build but fail the tests, and breaks only 33 samples, for a net gain of 408.

\input{tables/tab_repairs}

\subsection{Feedback Rounds}
\label{subsec:res-rounds}

Table~\ref{tab:rounds} reports the round in which each feedback loop reached its goal, which is building for the compiler-feedback loop and passing the tests for the test-feedback loop. With compiler feedback only, 4{,}270 outputs build in the first round, 221 in the second, and 19 in the third, while 14 still do not build after three rounds. With test feedback, 3{,}831 outputs pass the tests in the first round, 455 in the second, and 106 in the third, while 132 do not pass within three rounds. The third round, therefore, reaches the goal for 0.4\% of the samples with compiler feedback and 2.3\% with test feedback.

\input{tables/tab_rounds}

\subsection{Semantic Judge}
\label{subsec:res-semantic}

Since LLM judges are not yet completely reliable~\cite{crupi_llm_judge} (Section~\ref{subsec:related-evaluation}), we validate the semantic judge on 50 outputs from the single-refinement configuration that build, whose test results are therefore known: 25 that pass and 25 that fail. Without reasoning, the judge labeled all 25 failing outputs as \emph{different} and 16 of the 25 passing ones as \emph{same}, an agreement of 82\%. With reasoning enabled, the agreement rose to 88\%, but the judge labeled four failing outputs as \emph{same}. We disabled reasoning because errors towards \emph{same} would inflate the results in cases where the tests cannot check them, whereas errors towards \emph{different} would at most lead us to underestimate the share of correct recoveries.

Table~\ref{tab:semantic} reports the verdicts of the semantic judge on the outputs that do not build, and the resulting share of samples that either pass the tests or are judged \emph{same}, meaning that the judge considers them semantically equivalent to the original. The judge considers 217 of the 343 outputs of the static stage that do not build semantically equivalent to the original, which raises the share of correct recoveries from 88.1\% to 92.9\%. The single-refinement configuration rises from 84.7\% to 87.4\%, while the two feedback loops rise by less than half a point, to 88.9\% and 97.2\%, respectively.

\input{tables/tab_semantic}

\subsection{Contribution of the Extended Plugin and the Cleaner}
\label{subsec:res-orig-vs-improved}
Table~\ref{tab:orig_vs_improved} compares the three configurations when they receive Ghidra's output with the original plugin and when they receive the output of the static stage (i.e., the extended plugin and the cleaner). Applied directly to Ghidra's output, the model raises the share of samples that pass the tests from 13.8\% to at most 84.4\%. This is below the static stage's performance (88.1\%) with no model at runtime across all configurations and optimization levels.
The result does not change when we also count outputs that do not build and are judged \emph{same}, with the best configuration reaching 88.8\%, compared to 92.9\% for the static stage alone.

\input{tables/tab_orig_vs_improved}

Most of the difference comes from samples in which Ghidra's output with the original plugin refers to linear memory via a symbol it does not define. We did not measure the readability of the outputs obtained from the original plugin.

\subsection{Readability}
\label{subsec:res-readability}

Table~\ref{tab:readability} reports the mean scores of the readability judge on the 1{,}131 samples judged for all systems, one per function. The static stage obtains an overall score of 1.82, and its lowest score is on names (1.29), since the identifiers produced by Ghidra carry no meaning. All three configurations improve every criterion, and the largest gain is on names, which rise above 3.1. The overall score improves by 1.08 to 1.14 points over the static stage, and only one sample, the same sample in all three configurations, receives a lower overall score. The differences between the configurations are small. The single-refinement configuration and the compiler-feedback loop obtain the same overall score, while the test-feedback loop is 0.06 points higher than both.
Readability decreases with optimization level across all systems, primarily between \texttt{-O0} and \texttt{-O2}. The decrease is most evident in control flow, where the test-feedback loop scores 4.10 at \texttt{-O0} and 2.56 at \texttt{-O3}.

\input{tables/tab_readability}

%% file: tables/tab_levels.tex
\begin{table}[t]
\centering
\caption{Share of samples that pass the tests, by optimization level. Each optimization level contains 1{,}131 samples. \emph{Ghidra only} is Ghidra's output with the original or with our extended plugin, and \emph{static stage} is Ghidra with our extended plugin, followed by the static cleaner.}
\label{tab:levels}
\footnotesize
\setlength{\tabcolsep}{4pt}
\begin{tabular}{lrrrr}
\toprule
 & \multicolumn{4}{c}{Samples that pass the tests} \\
\cmidrule(lr){2-5}
System & \texttt{-O0} & \texttt{-O1} & \texttt{-O2} & \texttt{-O3} \\
\midrule
Ghidra only, original plugin & 13.3\% & 18.1\% & 11.9\% & 11.8\% \\
Ghidra only, extended plugin & 24.4\% & 45.7\% & 48.4\% & 48.5\% \\
Static stage & 88.9\% & 87.9\% & 87.7\% & 87.7\% \\
\midrule
Single refinement & 88.3\% & 87.1\% & 81.8\% & 81.5\% \\
Compiler-feedback loop & 91.0\% & 90.9\% & 86.9\% & 86.5\% \\
Test-feedback loop & 98.2\% & 97.7\% & 96.3\% & 96.1\% \\
\bottomrule
\end{tabular}
\end{table}

%% file: tables/tab_exec.tex
\begin{table*}[th]
\centering
\caption{Recompilability and test pass rate on all 4{,}524 samples: share of outputs that compile, link with the test program, and pass the tests. \emph{Ghidra only} is Ghidra's output with the original or the extended plugin, and \emph{strict} and \emph{permissive} are the two compilation modes described in Section~\ref{subsec:evaluation}. \emph{Builds, fails} is the share of outputs that link but fail the tests.}
\label{tab:exec}
\small
\setlength{\tabcolsep}{5pt}
\begin{tabular}{lrrrrr}
\toprule
System & \multicolumn{2}{c}{Compiles} & Links & Passes & Builds, fails \\
\cmidrule(lr){2-3}
 & strict & permissive & & & \\
\midrule
Ghidra only, original plugin & 14.1\% & 14.1\% & 14.1\% & 13.8\% & 0.3\% \\
Ghidra only, extended plugin & 42.6\% & 42.6\% & 42.6\% & 41.7\% & 0.9\% \\
Static stage & 73.5\% & 92.4\% & 92.4\% & 88.1\% & 4.4\% \\
\midrule
Single refinement & 92.9\% & 94.5\% & 94.4\% & 84.7\% & 9.7\% \\
Compiler-feedback loop & 98.0\% & 99.8\% & 99.7\% & 88.8\% & 10.9\% \\
Test-feedback loop & 98.1\% & 99.9\% & 99.7\% & \textbf{97.1\%} & 2.6\% \\
\bottomrule
\end{tabular}
\end{table*}

%% file: tables/tab_repairs.tex
\begin{table}[t]
\centering
\caption{Each row compares one LLM configuration with the static stage. \emph{Repaired} samples do not pass the tests with the static stage but pass them with that configuration, and \emph{broken} samples do the opposite. Repaired samples are split by the reason the static stage fails, and the numbers in parentheses indicate the size of each group. \emph{Net} is repaired minus broken.}
\label{tab:repairs}
\footnotesize
\setlength{\tabcolsep}{3.5pt}
\begin{tabular}{lrrrr}
\toprule
 & \multicolumn{2}{c}{Repaired} & Broken & Net \\
\cmidrule(lr){2-3}
 & \begin{tabular}[b]{@{}r@{}}not built\\(343)\end{tabular} & \begin{tabular}[b]{@{}r@{}}built, failed\\(197)\end{tabular} & (of 3{,}984) & \\
\midrule
Single refinement & 187 & 42 & 382 & $-153$ \\
Compiler-feedback loop & 225 & 43 & 234 & $+34$ \\
Test-feedback loop & 295 & 146 & 33 & $+408$ \\
\bottomrule
\end{tabular}
\end{table}

%% file: tables/tab_rounds.tex
\begin{table}[t]
\centering
\caption{Share of the 4{,}524 samples for which each feedback loop reaches its goal in each round: the code builds (compiler feedback) or passes the tests (test feedback). Round~1 is shared with single refinement.}
\label{tab:rounds}
\footnotesize
\setlength{\tabcolsep}{4pt}
\begin{tabular}{lrrrr}
\toprule
 & \multicolumn{3}{c}{Round} & \\
\cmidrule(lr){2-4}
System & 1 & 2 & 3 & Not reached \\
\midrule
Compiler-feedback loop & 94.4\% & 4.9\% & 0.4\% & 0.3\% \\
Test-feedback loop & 84.7\% & 10.1\% & 2.3\% & 2.9\% \\
\bottomrule
\end{tabular}
\end{table}

%% file: tables/tab_semantic.tex
\begin{table}[t]
\centering
\caption{Semantic judge on the outputs that do not build. The last column counts the samples that pass the tests or do not build and are judged \emph{same}.}
\label{tab:semantic}
\footnotesize
\setlength{\tabcolsep}{4pt}
\begin{tabular}{lrrrr}
\toprule
System & Passes & \begin{tabular}[b]{@{}r@{}}Not\\built\end{tabular} & \begin{tabular}[b]{@{}r@{}}Judged\\\emph{same}\end{tabular} & \begin{tabular}[b]{@{}r@{}}Passes or\\\emph{same}\end{tabular} \\
\midrule
Static stage & 88.1\% & 343 & 217 (63.3\%) & 92.9\% \\
Single refinement & 84.7\% & 254 & 123 (48.4\%) & 87.4\% \\
Compiler-feedback loop & 88.8\% & 14 & 6 (42.9\%) & 88.9\% \\
Test-feedback loop & 97.1\% & 14 & 6 (42.9\%) & \textbf{97.2\%} \\
\bottomrule
\end{tabular}
\end{table}

%% file: tables/tab_orig_vs_improved.tex
\begin{table*}[th]
\centering
\caption{The LLM configurations on the two inputs, evaluated on the same 4{,}524 samples: Ghidra's output with the original plugin (\emph{Orig.}) and the output of the static stage (\emph{Static}). \emph{No LLM} is the input itself (Ghidra's original plugin's output and the static stage output). \emph{Compiles} refers to permissive mode. \emph{Passes or same} also counts the outputs that do not build and are judged \emph{same}. The semantic judge was not run on the \emph{Orig.} input with \emph{No LLM}, hence the dash.}
\label{tab:orig_vs_improved}
\footnotesize
\setlength{\tabcolsep}{4pt}
\begin{tabular}{lrrrrrrrr}
\toprule
 & \multicolumn{2}{c}{Compiles} & \multicolumn{2}{c}{Links} & \multicolumn{2}{c}{Passes} & \multicolumn{2}{c}{Passes or same} \\
\cmidrule(lr){2-3}\cmidrule(lr){4-5}\cmidrule(lr){6-7}\cmidrule(lr){8-9}
System & Orig. & Static & Orig. & Static & Orig. & Static & Orig. & Static \\
\midrule
No LLM & 14.1\% & 92.4\% & 14.1\% & 92.4\% & 13.8\% & 88.1\% & -- & 92.9\% \\
Single refinement & 85.3\% & 94.5\% & 72.6\% & 94.4\% & 65.9\% & 84.7\% & 78.7\% & 87.4\% \\
Compiler-feedback loop & 98.4\% & 99.8\% & 88.8\% & 99.7\% & 76.2\% & 88.8\% & 80.7\% & 88.9\% \\
Test-feedback loop & 99.5\% & 99.9\% & 88.8\% & 99.7\% & 84.4\% & 97.1\% & 88.8\% & 97.2\% \\
\bottomrule
\end{tabular}
\end{table*}

%% file: tables/tab_readability.tex
\begin{table}[t]
\centering
\caption{Mean readability scores (1--5) on 1{,}131 samples, one per function at a randomly chosen optimization level, judged for all systems.}
\label{tab:readability}
\footnotesize
\setlength{\tabcolsep}{4pt}
\begin{tabular}{lrrrr}
\toprule
 & \multicolumn{4}{c}{Mean readability score (1--5)} \\
\cmidrule(lr){2-5}
System & Names & Types & Control flow & Overall \\
\midrule
Static stage & 1.29 & 2.40 & 2.49 & 1.82 \\
Single refinement & 3.19 & 3.29 & 3.06 & 2.90 \\
Compiler-feedback loop & 3.20 & 3.29 & 3.06 & 2.90 \\
Test-feedback loop & 3.24 & 3.34 & 3.11 & 2.96 \\
\bottomrule
\end{tabular}
\end{table}

%% file: sections/discussion.tex
\section{Discussion}
\label{sec:discussion}

\textbf{Decompilers and Language Models.}
\label{subsec:disc-tools}
While most researchers have focused on the use of LLMs to post-process and improve the output of an existing decompiler, our results show that by far the largest gain in correctness comes from using LLMs to improve the decompiler itself or to add new static refinement components. 
Our improved static stage raises the share of samples that pass the tests from 13.8\% obtained with the existing Ghidra plugin to a stunning 88.1\%. 
On top of that, using a single-refinement configuration slightly lowers correctness and even a compiler-feedback loop brings only a marginal improvement. Only the test-feedback loop, which relies on information that is usually unavailable to the analyst, substantially improves the results. However, when applied directly to Ghidra's output with the original plugin, the same configurations remain below the static stage alone, even with test feedback. 

The reason is that the decompiler and the LLM have access to different information. For instance, the first can recover constant data stored in linear memory while an LLM used as post-processor has access only to what the decompiler prints. For instance, if a string is referred to only by its address, the model has no way to recover it, which may lead it to hallucinate the missing information. Improving the tools first allows them to export all information the model might need afterward. Moreover, once a limitation of a tool is identified, a single correction solves it for every function with the same problem, whereas a language model has to solve the same problem again for each function, and each of these calls has a cost. For instance, some of the remaining failures of the static stage would disappear by adding a simple \texttt{\#include}, which only requires a change to the static cleaner. We did not make this change because we identified it on the evaluation dataset, and it would tune the tools on the test set. Finally, a coding agent can apply such changes more quickly than writing code by hand, making it easier to adapt the tools to different needs.
However, the model remains useful for things static analysis alone cannot recover, such as meaningful variable names and types (Figure~\ref{fig:lost_info}), and names are indeed where readability improves the most (Section~\ref{subsec:res-readability}). 

\textbf{Regressions and Remaining Failures.}
\label{subsec:disc-regressions}
As Table~\ref{tab:exec} shows, a single refinement pass actually \textit{lowers} the number of samples that pass the tests compared with the static stage alone.
Out of the 382 samples that are damaged by the pass, 161 are due to the fact that the output no longer compiles correctly, and compiler feedback repairs most of these errors. In the other 221, the output builds but computes something else, so these errors remain even with compiler feedback.

The reason for these failures is that the model does not limit itself to renaming variables but also rewrites the code into a more natural form. When a program is optimized by the compiler, its decompiled code depends on details that may look like noise, such as temporary variables, the order of instructions, or the scope of variables, and changing them can alter the result (Appendix~\ref{app:regressions}). Constructs of this kind, which we detect by pattern matching, appear in 21\% of the samples at \texttt{-O0} and in 54\% at \texttt{-O3}, while in the samples without them the output builds but fails the tests in only about 2\% of cases. 

After the test-feedback loop, 132 samples still fail the tests. 
In 39 of them, the function uses variable-length arrays, which the static stage does not handle and the model cannot always repair.
To check whether these failures depend on the model, we repeated the three configurations with Claude Opus 5.5 on these 132 samples, using the same prompt, feedback, number of rounds, and default reasoning effort (medium). The single-refinement configuration passes the tests in 69 of them, the compiler-feedback loop in 85, and the test-feedback loop in all 132. The remaining failures therefore seem to require more advanced models to be fixed.

\textbf{Implications for Analysts.}
\label{subsec:disc-implications}
Our experiments show the model's output is easier to read but should not be trusted on its own, since its errors can build, look plausible, and go unnoticed when the code is recompiled. 
An analyst rarely has test cases for the unknown module, but does have the module itself and can execute it. Comparing the module and the recovered code with some form of differential fuzzing could provide the signal that the test-feedback loop shows to be effective, without the need for a comprehensive test suite. We did not evaluate this approach and leave it to future work.

The cost of language models is a further consideration. With a hosted model, each call has a price, whereas running a model locally requires powerful hardware. Since even a Hello World program compiles to a module with 55 functions (Section~\ref{sec:motivation}), refining every function of a large module may not yet scale. A coding agent, instead, is a powerful resource for building or improving existing tools and, in our experience, considerably simplifies this kind of work.

\textbf{Ethics Considerations.} Our experiments only use public benchmark functions and do not analyze third-party or malicious modules. Like any decompiler, our tools are dual-use: while helping analysts for legitimate purposes, they may also help an attacker reverse-engineer a module. The main risk comes from LLM hallucinations that could mislead an analyst, which is why we use behavioral tests as the main measure of correctness.

%% file: sections/conclusions.tex
\section{Conclusions}
\label{sec:conclusions}

In this work, we studied how and to what extent a large language model can contribute to WebAssembly decompilation. Its largest contribution came from helping to build the tools: a static stage developed with a coding agent raises the share of samples that pass their tests from 13.8\% to 88.1\% without any model at runtime, while applying the model directly to Ghidra's output does not reach this level. On top of the static stage, the model makes the code easier to read, but without test feedback, it does not substantially improve correctness and, in some cases, introduces errors. With test feedback, it repairs most of these errors, suggesting that a signal of failure is enough for it to correct them. Since an analyst can execute the module, comparing it with the recovered code is a promising way to provide this signal, which we leave to future work.

%% file: appendix.tex
\section{DecBench Metrics}
\label{app:decbench}

DecBench~\cite{decbench2026} evaluates each decompiled function using three metrics: 
\begin{enumerate}
    \item \textbf{Control-flow structure correctness.} They use a Graph Edit Distance (GED), i.e., the number of modifications needed to turn the Control Flow Graph (CFG) of the decompiled code into the CFG of the original code.
    \item \textbf{Type correctness.} They compare the type of each variable with the one in the DWARF debug information, matching variables by argument position, stack offset, and the instruction addresses at which they are used.
    \item \textbf{Recompilation correctness.} They recompile the decompiled function with the original compiler and flags, after automatically repairing compilation errors, and compare the resulting instructions with the original ones, ignoring operands that depend on linking, such as addresses.
\end{enumerate}
For each metric, DecBench reports the share of functions with a perfect score, and the \emph{Union} is the share of functions that are perfect on at least one of the three.

We run DecBench's implementation, which supports native binaries, and adapt only its inputs to WebAssembly. We treat \texttt{long} and \texttt{size\_t} as 32-bit types, as in WebAssembly's 32-bit data model, and then we compare the recompiled code with the original object file using \texttt{wasm-objdump}~\cite{wabt}. DecBench also matches variables by the addresses of the instructions that use them, but this is not possible in our case because our outputs are plain C code without this information, and DecBench supports addresses only in native binaries. Variables that are neither arguments nor stored on the stack are therefore matched by name. As in the rest of the paper, we evaluate only the function under test.

\input{tables/tab_decbench}

Table~\ref{tab:decbench} reports the results at \texttt{-O0} and \texttt{-O2}, since the values at \texttt{-O1} and \texttt{-O3} are similar to those at \texttt{-O2}. Overall across all four levels, the Union rises from 33.2\% for the static stage to 41.6--41.8\% with the model, but the three configurations yield almost the same values. The metrics also rank the single-refinement configuration above the static stage, although it passes fewer tests (Table~\ref{tab:exec}), confirming that code closer to the original is not necessarily correct. At \texttt{-O0}, type correctness decreases with the model because DecBench reads the stack offset of a variable from Ghidra's names, such as \texttt{local\_10}, and the model renames these variables.

\section{Regression Examples}
\label{app:regressions}

Table~\ref{tab:regression_examples} shows three samples that pass the tests with the static stage but not with the single-refinement configuration, one for each kind of construct discussed in Section~\ref{subsec:disc-regressions}.

\input{tables/tab_regression_examples}

\section{Prompts}
\label{app:prompt}

This appendix reports the prompts used in our experiments, exactly as sent to the models. Text in braces, such as \texttt{\{code\}}, is a placeholder that is replaced with the corresponding content before the prompt is sent.

\subsection{Recovery Prompt}
\label{app:prompt-recovery}

The prompt in Figure~\ref{fig:prompt-recovery} is used in the first round of all three configurations. The placeholder \texttt{\{code\}} is replaced with the output of the static cleaner or, in the comparison of Section~\ref{subsec:res-orig-vs-improved}, with Ghidra's output with the original plugin.

\begin{figure*}
\begin{Verbatim}[fontsize=\footnotesize,frame=single]
The C code below was produced by the Ghidra decompiler from a WebAssembly
module. It is the decompilation of ONE function, `func0`, together with any
helper functions it calls. It is a faithful but noisy transcription of the
compiled code: it may contain decompiler artifacts that stop it from
compiling, and its local identifiers carry no meaning.

Your task is to repair the mechanical artifacts and improve the names.
Nothing else.

NOTE: this is 32-bit WebAssembly: pointers are 32-bit integers. Calls to
C library functions keep their real names (strlen, malloc, ...).

YOU MAY:
- add the #include directives the code needs
- replace Ghidra's type spellings with standard C types
  (undefined4, uint, dword, code, ...)
- fix syntactic artifacts: malformed or missing declarations, missing
  casts, unreferenced labels, Ghidra-specific intrinsic spellings
- give parameters and locals pointer, array or char* types where the code
  demonstrably uses them that way. If you give a variable a pointer type,
  rewrite the byte offsets used with it (p + i * 4) as element indexing
  (p[i]): pointer arithmetic already scales by the element size.
- rename parameters and local variables to meaningful names, based only
  on what the code demonstrably does

YOU MUST NOT:
- rename func0 or any other function, or change the number or order of
  their parameters
- write the body of any function whose body is not in the input
- add logic, statements, or control flow that is not in the input
- change arithmetic, constants, comparisons, or the order of operations
- delete or simplify code you cannot interpret
- "fix" logic that looks wrong: faithfulness to the input beats plausibility

IMPORTANT: it is acceptable for the result not to compile. Do NOT make it
compile at any cost. If something cannot be resolved without guessing,
leave it as it is and mark it /* unresolved */.

Return only the C code, in a single ```c block, with no explanation.

```c
{code}
```
\end{Verbatim}
\caption{Recovery prompt, sent in the first round of all three configurations (Appendix~\ref{app:prompt-recovery}).}
\label{fig:prompt-recovery}
\end{figure*}

\subsection{Follow-up Rounds}
\label{app:prompt-followup}

In both feedback loops, each follow-up round sends the prompt of the first round, followed by the text in Figure~\ref{fig:prompt-followup}a. The placeholder \texttt{\{previous\}} is replaced with the code returned in the previous round, and \texttt{\{feedback\}} with one of the two feedback messages below.

\begin{figure*}
\begin{Verbatim}[fontsize=\footnotesize,frame=single]
A previous attempt at this task produced this code:
```c
{previous}
```
{feedback}
Produce a new result that addresses this. The rules above still apply:
do not invent code to make it pass.
\end{Verbatim}
\centering\footnotesize (a) Follow-up text

\vspace{0.6em}
\begin{Verbatim}[fontsize=\footnotesize,frame=single]
It does not build. Compiler/linker output:
```
{errors}
```
\end{Verbatim}
\centering\footnotesize (b) Feedback when the code does not build

\vspace{0.6em}
\begin{Verbatim}[fontsize=\footnotesize,frame=single]
It builds, but it fails the function's test. The test is:
```c
{test}
```
Failed: {failure}
\end{Verbatim}
\centering\footnotesize (c) Feedback when the code builds but fails the tests
\caption{Follow-up rounds of the feedback loops (Appendix~\ref{app:prompt-followup}): the text appended to the recovery prompt (a), and the two feedback messages that replace \texttt{\{feedback\}} (b, c).}
\label{fig:prompt-followup}
\end{figure*}

\noindent When the code does not build (both feedback loops), the feedback contains the compiler and linker output, truncated to 2{,}000 characters (Figure~\ref{fig:prompt-followup}b).

\noindent When the code builds but fails the tests (test-feedback loop only), the feedback contains the test program and the first failed assertion, followed, when the return type of the function allows it, by the value returned by the call that failed (Figure~\ref{fig:prompt-followup}c).

\subsection{Semantic Judge Prompt}
\label{app:prompt-semantic}

Figure~\ref{fig:prompt-semantic} shows the prompt of the semantic judge. The placeholders \texttt{\{original\}} and \texttt{\{recovered\}} are replaced with the original source of the function, including its declarations and helper functions, and with the recovered code. The same placeholders are used in the readability judge prompt.

\begin{figure*}
\begin{Verbatim}[fontsize=\footnotesize,frame=single]
You are checking the output of a decompiler. Below are the ORIGINAL C source of a
function `func0` (with the declarations and helper functions it uses) and a
RECOVERED version of the same code, reconstructed from the compiled 32-bit
WebAssembly binary.

Decide whether the recovered code has the same behaviour as the original: for
every input the original accepts, does the recovered code produce the same
return value and the same effects (memory written through pointers, contents of
allocated memory, calls to library functions with the same arguments)?

Ignore everything that does not change behaviour: names, code style, loop
form, casts, decompiler type names, missing #include lines, whether the code
compiles, and the use of int for pointers (both are 32 bits in WebAssembly).

Do not assume the recovered code is correct because it looks similar, or wrong
because it looks different. Trace what it computes.

ORIGINAL:
```c
{original}
```

RECOVERED:
```c
{recovered}
```

Answer in JSON with "verdict" ("same" or "different") and "reason" (one or two
sentences; for "different", the first behavioural difference you found).
\end{Verbatim}
\caption{Semantic judge prompt (Appendix~\ref{app:prompt-semantic}).}
\label{fig:prompt-semantic}
\end{figure*}

\subsection{Readability Judge Prompt}
\label{app:prompt-readability}

Figure~\ref{fig:prompt-readability} shows the prompt of the readability judge.

\begin{figure*}
\begin{Verbatim}[fontsize=\footnotesize,frame=single]
You are rating how readable decompiled C code is. Below are the ORIGINAL C source
of a function `func0` and a RECOVERED version reconstructed from the compiled
32-bit WebAssembly binary. Use the original as the reference for what good
names and types look like. Do not judge correctness: rate only how readable and
informative the recovered code is.

Rate each criterion from 1 (poor) to 5 (as good as the original):
- names: do parameter, variable and helper names say what they hold or do?
- types: are types meaningful (pointers, arrays, char *, structs, bool) rather
  than decompiler placeholders (undefined4, int used for pointers)?
- control_flow: are loops and conditions as clear as in the original (no goto,
  no needless nesting, no redundant temporaries)?
- overall: how easy is the recovered code to understand?

ORIGINAL:
```c
{original}
```

RECOVERED:
```c
{recovered}
```

Answer in JSON with integer fields "names", "types", "control_flow", "overall".
\end{Verbatim}
\caption{Readability judge prompt (Appendix~\ref{app:prompt-readability}).}
\label{fig:prompt-readability}
\end{figure*}

%% file: tables/tab_decbench.tex
\begin{table*}[th]
\centering
\caption{DecBench metrics at \texttt{-O0} and \texttt{-O2}: share of samples with a perfect score on each metric and on at least one of them (\emph{Union}). Our systems are evaluated on the 1{,}131 functions of our dataset at each level. The DecBench rows come from its leaderboard~\cite{decbench2026} (November 2026), using datasets of native binaries compiled at the same levels, and are not directly comparable to ours.}
\label{tab:decbench}
\small
\setlength{\tabcolsep}{5pt}
\begin{tabular}{lrrrrrrrr}
\toprule
 & \multicolumn{4}{c}{\texttt{-O0}} & \multicolumn{4}{c}{\texttt{-O2}} \\
\cmidrule(lr){2-5} \cmidrule(lr){6-9}
System & Union & Structure & Types & Recompile & Union & Structure & Types & Recompile \\
\midrule
Ghidra only, original plugin & 61.8\% & 52.6\% & 21.0\% & 2.5\% & 22.8\% & 12.2\% & 11.4\% & 14.5\% \\
Ghidra only, extended plugin & 62.0\% & 52.7\% & 21.3\% & 2.4\% & 24.3\% & 12.2\% & 11.3\% & 16.7\% \\
Static stage & 63.1\% & 52.3\% & 21.3\% & 5.5\% & 23.4\% & 12.3\% & 11.3\% & 16.8\% \\
Single refinement & 69.4\% & 61.7\% & 17.1\% & 9.5\% & 31.7\% & 13.0\% & 17.5\% & 19.7\% \\
Compiler-feedback loop & 69.5\% & 61.8\% & 17.2\% & 9.5\% & 31.6\% & 12.9\% & 17.3\% & 19.9\% \\
Test-feedback loop & 68.5\% & 60.8\% & 17.1\% & 9.5\% & 32.4\% & 12.9\% & 17.5\% & 20.8\% \\
\midrule
\multicolumn{9}{l}{\emph{DecBench leaderboard}} \\
Ghidra & 37.5\% & 32.4\% & 10.6\% & 3.9\% & 26.4\% & 24.3\% & 4.3\% & 5.4\% \\
Hex-Rays & 49.1\% & 46.0\% & 10.0\% & 3.6\% & 32.9\% & 31.6\% & 4.8\% & 3.7\% \\
Kuna & 51.4\% & 48.4\% & 11.6\% & 5.4\% & 32.5\% & 31.6\% & 3.2\% & 6.7\% \\
\bottomrule
\end{tabular}
\end{table*}

%% file: tables/tab_regression_examples.tex
\begin{table*}[th]
\centering
\caption{Three regressions in the single-refinement configuration. In each case, the output of the static stage passes the tests, whereas the model’s output does not. Blue highlights the relevant detail in the static stage’s output, while red highlights the change introduced by the model.}
\label{tab:regression_examples}
\footnotesize
\setlength{\tabcolsep}{5pt}
\begin{tabular}{@{}llp{9.7cm}@{}}
\toprule
Static stage & Model & Effect \\
\midrule
\begin{tabular}[t]{@{}l@{}}
\texttt{iVar1 = iVar2;} \\
\texttt{if (p[-1] <= *p)} \\
\texttt{\ \ \textcolor{fix}{iVar1 = iVar3;}} \\
\texttt{iVar3 = iVar1;}
\end{tabular}
&
\begin{tabular}[t]{@{}l@{}}
\texttt{if (p[-1] <= *p)} \\
\texttt{\ \ \textcolor{artifact}{last = i;}}
\end{tabular}
&
\raggedright\textbf{Temporary variable.} The model removes \texttt{iVar1}, and renames \texttt{iVar3} to \texttt{last} and \texttt{iVar2} to \texttt{i}. When the condition holds, the static stage keeps the old value, while the model overwrites it. \tabularnewline
\midrule
\begin{tabular}[t]{@{}l@{}}
\texttt{\textcolor{fix}{do \{}} \\
\texttt{\ \ bVar1 = 99 < uVar5;} \\
\texttt{\ \ uVar5 = uVar5 / 10;} \\
\texttt{\textcolor{fix}{\} while (bVar1);}}
\end{tabular}
&
\begin{tabular}[t]{@{}l@{}}
\texttt{\textcolor{artifact}{while (temp > 99) \{}} \\
\texttt{\ \ temp = temp / 10;} \\
\texttt{\textcolor{artifact}{\}}}
\end{tabular}
&
\raggedright\textbf{Order of instructions.} A \texttt{do-while} becomes a \texttt{while}. The static stage always performs at least one division, while the model checks first and performs one division fewer. \tabularnewline
\midrule
\begin{tabular}[t]{@{}l@{}}
\texttt{\textcolor{fix}{uVar2} = 0;} \\
\texttt{do \{} \\
\texttt{\ \ ...} \\
\texttt{\ \ \textcolor{fix}{uVar2} = \textcolor{fix}{uVar2} + 4;} \\
\texttt{\} while (...);} \\
\texttt{do \{} \\
\texttt{\ \ ...} \\
\texttt{\ \ \textcolor{fix}{uVar2} = \textcolor{fix}{uVar2} + 1;} \\
\texttt{\} while (...);}
\end{tabular}
&
\begin{tabular}[t]{@{}l@{}}
\texttt{\textcolor{artifact}{idx} = 0;} \\
\texttt{\textcolor{artifact}{block} = 0;} \\
\texttt{do \{} \\
\texttt{\ \ ...} \\
\texttt{\ \ \textcolor{artifact}{block} += 4;} \\
\texttt{\} while (...);} \\
\texttt{do \{} \\
\texttt{\ \ ...} \\
\texttt{\ \ \textcolor{artifact}{idx}++;} \\
\texttt{\} while (...);}
\end{tabular}
&
\raggedright\textbf{Scope of a variable.} The static stage uses the same counter in both loops, so the second continues from where the first stopped. The model uses a separate counter for each loop, so the second starts over. \tabularnewline
\bottomrule
\end{tabular}
\end{table*}

%% file: main.bbl
\begin{thebibliography}{10}
\providecommand{\url}[1]{#1}
\csname url@samestyle\endcsname
\providecommand{\newblock}{\relax}
\providecommand{\bibinfo}[2]{#2}
\providecommand{\BIBentrySTDinterwordspacing}{\spaceskip=0pt\relax}
\providecommand{\BIBentryALTinterwordstretchfactor}{4}
\providecommand{\BIBentryALTinterwordspacing}{\spaceskip=\fontdimen2\font plus
\BIBentryALTinterwordstretchfactor\fontdimen3\font minus
  \fontdimen4\font\relax}
\providecommand{\BIBforeignlanguage}[2]{{%
\expandafter\ifx\csname l@#1\endcsname\relax
\typeout{** WARNING: IEEEtran.bst: No hyphenation pattern has been}%
\typeout{** loaded for the language `#1'. Using the pattern for}%
\typeout{** the default language instead.}%
\else
\language=\csname l@#1\endcsname
\fi
#2}}
\providecommand{\BIBdecl}{\relax}
\BIBdecl

\bibitem{wasmtime_git}
\BIBentryALTinterwordspacing
bytecodealliance, ``Wasmtime {GitHub} repository,'' Sep. 2026. [Online].
  Available: \url{https://github.com/bytecodealliance/wasmtime}
\BIBentrySTDinterwordspacing

\bibitem{WasmEdge_git}
\BIBentryALTinterwordspacing
{WasmEdge}, ``{WasmEdge} {GitHub} repository,'' Sep. 2026. [Online]. Available:
  \url{https://github.com/WasmEdge/WasmEdge}
\BIBentrySTDinterwordspacing

\bibitem{wasm_runtimes_survey}
\BIBentryALTinterwordspacing
Y.~Zhang, M.~Liu, H.~Wang, Y.~Ma, G.~Huang, and X.~Liu, ``Research on
  webassembly runtimes: A survey,'' \emph{ACM Trans. Softw. Eng. Methodol.},
  vol.~34, no.~8, Oct. 2025. [Online]. Available:
  \url{https://doi.org/10.1145/3714465}
\BIBentrySTDinterwordspacing

\bibitem{wasm_in_the_wild}
\BIBentryALTinterwordspacing
M.~Musch, C.~Wressnegger, M.~Johns, and K.~Rieck,
  \emph{\BIBforeignlanguage{en}{New Kid on the Web: A Study on the Prevalence
  of WebAssembly in the Wild}}, ser. Lecture Notes in Computer Science.\hskip
  1em plus 0.5em minus 0.4em\relax Cham: Springer International Publishing,
  2019, vol. 11543, p. 23–42. [Online]. Available:
  \url{http://link.springer.com/10.1007/978-3-030-22038-9_2}
\BIBentrySTDinterwordspacing

\bibitem{wasm_empirical_study}
\BIBentryALTinterwordspacing
A.~Hilbig, D.~Lehmann, and M.~Pradel, ``An empirical study of real-world
  webassembly binaries: Security, languages, use cases,'' in \emph{Proceedings
  of the Web Conference 2021}, ser. WWW '21.\hskip 1em plus 0.5em minus
  0.4em\relax New York, NY, USA: Association for Computing Machinery, 2021, p.
  2696–2708. [Online]. Available:
  \url{https://doi.org/10.1145/3442381.3450138}
\BIBentrySTDinterwordspacing

\bibitem{lehmann_old_new}
\BIBentryALTinterwordspacing
D.~Lehmann, J.~Kinder, and M.~Pradel, ``Everything old is new again: Binary
  security of {WebAssembly},'' in \emph{29th USENIX Security Symposium (USENIX
  Security 20)}.\hskip 1em plus 0.5em minus 0.4em\relax USENIX Association,
  Aug. 2020, pp. 217--234. [Online]. Available:
  \url{https://www.usenix.org/conference/usenixsecurity20/presentation/lehmann}
\BIBentrySTDinterwordspacing

\bibitem{massidda_secrypt}
E.~Massidda, L.~Pisu, D.~Maiorca, and G.~Giacinto, ``Bringing binary
  exploitation at port 80: Understanding c vulnerabilities in webassembly,'' in
  \emph{Proceedings of the 21st International Conference on Security and
  Cryptography - SECRYPT}, INSTICC.\hskip 1em plus 0.5em minus 0.4em\relax
  SciTePress, 2024, pp. 552--559.

\bibitem{wasm_corrias}
L.~Corrias, L.~Pisu, D.~Maiorca, and G.~Giacinto, ``An analysis of modern web
  security vulnerabilities inside webassembly applications,'' in
  \emph{Proceedings of the 12th International Conference on Information Systems
  Security and Privacy - Volume 1: ICISSP}, INSTICC.\hskip 1em plus 0.5em minus
  0.4em\relax SciTePress, 2026, pp. 317--324.

\bibitem{soi2026androwasm}
\BIBentryALTinterwordspacing
D.~Soi, S.~L. Sanna, L.~Pisu, L.~Regano, and G.~Giacinto, ``{AndroWasm}: an
  empirical study on android malware obfuscation through {WebAssembly},'' in
  \emph{Proceedings of the Joint National Conference on Cybersecurity (ITASEC
  \& SERICS 2026), Cagliari, Italy, February 09--13, 2026}, ser. CEUR Workshop
  Proceedings, D.~Maiorca and P.~Samarati, Eds., vol. 4198.\hskip 1em plus
  0.5em minus 0.4em\relax CEUR-WS.org, 2026. [Online]. Available:
  \url{https://ceur-ws.org/Vol-4198/paper36.pdf}
\BIBentrySTDinterwordspacing

\bibitem{ghidra_git}
\BIBentryALTinterwordspacing
{National Security Agency}, ``Ghidra {GitHub} repository,'' Sep. 2026.
  [Online]. Available: \url{https://github.com/NationalSecurityAgency/ghidra}
\BIBentrySTDinterwordspacing

\bibitem{wadec}
\BIBentryALTinterwordspacing
X.~She, Y.~Zhao, and H.~Wang, ``Wadec: Decompiling webassembly using large
  language model,'' in \emph{Proceedings of the 39th IEEE/ACM International
  Conference on Automated Software Engineering}, ser. ASE ’24.\hskip 1em plus
  0.5em minus 0.4em\relax New York, NY, USA: Association for Computing
  Machinery, Oct. 2024, p. 481–492. [Online]. Available:
  \url{https://dl.acm.org/doi/10.1145/3691620.3695020}
\BIBentrySTDinterwordspacing

\bibitem{stacksight}
W.~Fang, Z.~Zhou, J.~He, and W.~Wang, ``{StackSight}: Unveiling {WebAssembly}
  through large language models and neurosymbolic chain-of-thought
  decompilation,'' in \emph{Proceedings of the 41st International Conference on
  Machine Learning}, ser. ICML'24.\hskip 1em plus 0.5em minus 0.4em\relax
  JMLR.org, 2024.

\bibitem{ghidrawasm_github}
\BIBentryALTinterwordspacing
R.~Xiao, ``nneonneo/ghidra-wasm-plugin,'' Jul. 2026. [Online]. Available:
  \url{https://github.com/nneonneo/ghidra-wasm-plugin}
\BIBentrySTDinterwordspacing

\bibitem{llm_decompilation_survey}
\BIBentryALTinterwordspacing
Y.~Wang, Y.~Tian, H.~Wei, and F.~Wang, ``Large language models for binary
  decompilation: Paradigms, evaluation, and challenges,'' in \emph{Proceedings
  of the 2026 6th International Conference on Computer Network Security and
  Software Engineering}, ser. CNSSE '26.\hskip 1em plus 0.5em minus 0.4em\relax
  New York, NY, USA: Association for Computing Machinery, 2026, p. 212–218.
  [Online]. Available: \url{https://doi.org/10.1145/3803633.3803666}
\BIBentrySTDinterwordspacing

\bibitem{llm4decompile}
\BIBentryALTinterwordspacing
H.~Tan, Q.~Luo, J.~Li, and Y.~Zhang, ``Llm4decompile: Decompiling binary code
  with large language models,'' in \emph{Proceedings of the 2024 Conference on
  Empirical Methods in Natural Language Processing}, 2024, p. 3473–3487,
  arXiv:2403.05286 [cs.PL]. [Online]. Available:
  \url{http://arxiv.org/abs/2403.05286}
\BIBentrySTDinterwordspacing

\bibitem{decllm}
\BIBentryALTinterwordspacing
W.~K. Wong, D.~Wu, H.~Wang, Z.~Li, Z.~Liu, S.~Wang, Q.~Tang, S.~Nie, and S.~Wu,
  ``Decllm: Llm-augmented recompilable decompilation for enabling programmatic
  use of decompiled code,'' \emph{Proc. ACM Softw. Eng.}, vol.~2, no. ISSTA,
  Jun. 2025. [Online]. Available: \url{https://doi.org/10.1145/3728958}
\BIBentrySTDinterwordspacing

\bibitem{decompilebench}
\BIBentryALTinterwordspacing
Z.~Gao, Y.~Cui, H.~Wang, S.~Qin, Y.~Wang, Z.~Bolun, and C.~Zhang,
  ``{D}ecompile{B}ench: A comprehensive benchmark for evaluating decompilers in
  real-world scenarios,'' in \emph{Findings of the Association for
  Computational Linguistics: ACL 2025}, W.~Che, J.~Nabende, E.~Shutova, and
  M.~T. Pilehvar, Eds.\hskip 1em plus 0.5em minus 0.4em\relax Vienna, Austria:
  Association for Computational Linguistics, Jul. 2025, pp. 23\,250--23\,267.
  [Online]. Available: \url{https://aclanthology.org/2025.findings-acl.1194/}
\BIBentrySTDinterwordspacing

\bibitem{anon_code}
\BIBentryALTinterwordspacing
{Anonymous}, ``{wasm-decompilation}: Code, dataset, and results,'' Nov. 2026.
  [Online]. Available:
  \url{https://anonymous.4open.science/r/wasm-decompilation-8578/}
\BIBentrySTDinterwordspacing

\bibitem{anon_plugin}
\BIBentryALTinterwordspacing
------, ``Extended {Ghidra} {WebAssembly} plugin,'' Nov. 2026. [Online].
  Available: \url{https://anonymous.4open.science/r/ghidra-wasm-plugin-F60E/}
\BIBentrySTDinterwordspacing

\bibitem{wasm_2017}
\BIBentryALTinterwordspacing
A.~Haas, A.~Rossberg, D.~L. Schuff, B.~L. Titzer, M.~Holman, D.~Gohman,
  L.~Wagner, A.~Zakai, and J.~Bastien, ``Bringing the web up to speed with
  webassembly,'' in \emph{Proceedings of the 38th ACM SIGPLAN Conference on
  Programming Language Design and Implementation}, ser. PLDI 2017.\hskip 1em
  plus 0.5em minus 0.4em\relax New York, NY, USA: Association for Computing
  Machinery, Jun. 2017, p. 185–200. [Online]. Available:
  \url{https://dl.acm.org/doi/10.1145/3062341.3062363}
\BIBentrySTDinterwordspacing

\bibitem{wasmspec}
\BIBentryALTinterwordspacing
``{WebAssembly Core Specification},'' W3C Candidate Recommendation Draft,
  Release 3.0, W3C, 2026. [Online]. Available:
  \url{https://www.w3.org/TR/wasm-core-2/}
\BIBentrySTDinterwordspacing

\bibitem{emcc_git}
\BIBentryALTinterwordspacing
{Emscripten Contributors}, ``Emscripten: An {LLVM}-to-{WebAssembly} compiler,''
  Sep. 2026. [Online]. Available:
  \url{https://github.com/emscripten-core/emscripten}
\BIBentrySTDinterwordspacing

\bibitem{llvm}
C.~Lattner and V.~Adve, ``Llvm: a compilation framework for lifelong program
  analysis \& transformation,'' in \emph{International Symposium on Code
  Generation and Optimization, 2004. CGO 2004.}, 2004, pp. 75--86.

\bibitem{musl}
\BIBentryALTinterwordspacing
``musl libc.'' [Online]. Available: \url{https://musl.libc.org/}
\BIBentrySTDinterwordspacing

\bibitem{dlmalloc}
\BIBentryALTinterwordspacing
D.~Lea, ``A memory allocator.'' [Online]. Available:
  \url{https://gee.cs.oswego.edu/dl/html/malloc.html}
\BIBentrySTDinterwordspacing

\bibitem{wasi}
\BIBentryALTinterwordspacing
{WebAssembly Community Group}, ``{WASI: WebAssembly System Interface},'' 2026.
  [Online]. Available: \url{https://github.com/WebAssembly/WASI}
\BIBentrySTDinterwordspacing

\bibitem{emscripten_optimizing}
\BIBentryALTinterwordspacing
``Optimizing code,'' Emscripten documentation, 2026. [Online]. Available:
  \url{https://emscripten.org/docs/optimizing/Optimizing-Code.html}
\BIBentrySTDinterwordspacing

\bibitem{binaryen}
\BIBentryALTinterwordspacing
{WebAssembly Community Group}, ``Binaryen: Optimizer and compiler/toolchain
  library for {WebAssembly},'' Sep. 2026. [Online]. Available:
  \url{https://github.com/WebAssembly/binaryen}
\BIBentrySTDinterwordspacing

\bibitem{andriesse2016}
\BIBentryALTinterwordspacing
D.~Andriesse, X.~Chen, V.~van~der Veen, A.~Slowinska, and H.~Bos, ``An
  {In-Depth} analysis of disassembly on {Full-Scale} x86/x64 binaries,'' in
  \emph{25th USENIX Security Symposium (USENIX Security 16)}.\hskip 1em plus
  0.5em minus 0.4em\relax Austin, TX: USENIX Association, Aug. 2016, pp.
  583--600. [Online]. Available:
  \url{https://www.usenix.org/conference/usenixsecurity16/technical-sessions/presentation/andriesse}
\BIBentrySTDinterwordspacing

\bibitem{cifuentes1994}
C.~Cifuentes, ``Reverse compilation techniques,'' Ph.D. dissertation,
  Queensland University of Technology, Brisbane, 1994.

\bibitem{retypd}
\BIBentryALTinterwordspacing
M.~Noonan, A.~Loginov, and D.~Cok, ``Polymorphic type inference for machine
  code,'' \emph{SIGPLAN Not.}, vol.~51, no.~6, p. 27–41, Jun. 2016. [Online].
  Available: \url{https://doi.org/10.1145/2980983.2908119}
\BIBentrySTDinterwordspacing

\bibitem{nativedecomp_semantics}
\BIBentryALTinterwordspacing
E.~J. Schwartz, M.~Woo, J.~Lee, and D.~Brumley, ``Native x86 decompilation
  using {Semantics-Preserving} structural analysis and iterative {Control-Flow}
  structuring,'' in \emph{22nd USENIX Security Symposium (USENIX Security
  13)}.\hskip 1em plus 0.5em minus 0.4em\relax Washington, D.C.: USENIX
  Association, Aug. 2013, pp. 353--368. [Online]. Available:
  \url{https://www.usenix.org/conference/usenixsecurity13/technical-sessions/presentation/schwartz}
\BIBentrySTDinterwordspacing

\bibitem{wabt}
\BIBentryALTinterwordspacing
{WebAssembly Community Group}, ``{WABT}: The {WebAssembly} binary toolkit,''
  Oct. 2026. [Online]. Available: \url{https://github.com/WebAssembly/wabt}
\BIBentrySTDinterwordspacing

\bibitem{agentic_ai}
M.~Abou~Ali, F.~Dornaika, and J.~Charafeddine, ``Agentic ai: a comprehensive
  survey of architectures, applications, and future directions,''
  \emph{Artificial Intelligence Review}, vol.~59, no.~1, p.~11, Nov. 2025.

\bibitem{kuna}
\BIBentryALTinterwordspacing
Z.~L. Basque, ``{Kuna}: An agent-first decompiler,'' 2026. [Online]. Available:
  \url{https://github.com/Noelo-Lab/kuna}
\BIBentrySTDinterwordspacing

\bibitem{hallucination_survey}
Z.~Ji, N.~Lee, R.~Frieske, T.~Yu, D.~Su, Y.~Xu, E.~Ishii, Y.~J. Bang,
  A.~Madotto, and P.~Fung, ``Survey of hallucination in natural language
  generation,'' \emph{ACM computing surveys}, vol.~55, no.~12, pp. 1--38, 2023.

\bibitem{jeb}
\BIBentryALTinterwordspacing
{PNF Software}, ``{JEB} decompiler: {WebAssembly} modules.'' [Online].
  Available: \url{https://pnfsoftware.com/jeb/manual/webassembly/}
\BIBentrySTDinterwordspacing

\bibitem{ida9}
\BIBentryALTinterwordspacing
{Hex-Rays}, ``{IDA} 9.0 release notes,'' 2024. [Online]. Available:
  \url{https://docs.hex-rays.com/release-notes/9_0}
\BIBentrySTDinterwordspacing

\bibitem{wasm_decomp_study}
W.-C. Wu, Y.~Yan, H.~D. Egilsson, D.~Park, S.~Chan, C.~Hauser, and W.~Wang,
  ``Is this the same code? {A} comprehensive study of decompilation techniques
  for {WebAssembly} binaries,'' in \emph{International Conference on Security
  and Privacy in Communication Systems}.\hskip 1em plus 0.5em minus 0.4em\relax
  Springer, 2024, pp. 108--130.

\bibitem{notdec}
\BIBentryALTinterwordspacing
J.~Wang, N.~He, T.~Liu, J.~Wang, and H.~Wang, ``Notdec: Webassembly
  decompilation with inter-procedural type recovery,'' in \emph{Proceedings of
  the 2026 IEEE/ACM 48th International Conference on Software Engineering},
  ser. ICSE '26.\hskip 1em plus 0.5em minus 0.4em\relax New York, NY, USA:
  Association for Computing Machinery, 2026, p. 3813–3824. [Online].
  Available: \url{https://doi.org/10.1145/3744916.3787762}
\BIBentrySTDinterwordspacing

\bibitem{findind_the_dwarf}
\BIBentryALTinterwordspacing
D.~Lehmann and M.~Pradel, ``\BIBforeignlanguage{en}{Finding the dwarf:
  Recovering precise types from webassembly binaries},'' in
  \emph{\BIBforeignlanguage{en}{Proceedings of the 43rd ACM SIGPLAN
  International Conference on Programming Language Design and
  Implementation}}.\hskip 1em plus 0.5em minus 0.4em\relax San Diego CA USA:
  ACM, Jun. 2022, p. 410–425. [Online]. Available:
  \url{https://dl.acm.org/doi/10.1145/3519939.3523449}
\BIBentrySTDinterwordspacing

\bibitem{degpt}
P.~Hu, R.~Liang, and K.~Chen, ``Degpt: Optimizing decompiler output with llm.''
  in \emph{NDSS}, 2024.

\bibitem{resym}
\BIBentryALTinterwordspacing
D.~Xie, Z.~Zhang, N.~Jiang, X.~Xu, L.~Tan, and X.~Zhang, ``Resym: Harnessing
  llms to recover variable and data structure symbols from stripped binaries,''
  in \emph{Proceedings of the 2024 on ACM SIGSAC Conference on Computer and
  Communications Security}, ser. CCS '24.\hskip 1em plus 0.5em minus
  0.4em\relax New York, NY, USA: Association for Computing Machinery, 2024, p.
  4554–4568. [Online]. Available:
  \url{https://doi.org/10.1145/3658644.3670340}
\BIBentrySTDinterwordspacing

\bibitem{decbench2026}
\BIBentryALTinterwordspacing
{Noelo Lab}, ``{DecBench}: A benchmarking suite for evaluating perfect
  decompilation,'' 2026. [Online]. Available:
  \url{https://github.com/Noelo-Lab/decbench}
\BIBentrySTDinterwordspacing

\bibitem{wabt_remove_decompile}
\BIBentryALTinterwordspacing
{sbc100}, ``{Remove wasm-decompile},'' GitHub Pull Request \#2769,
  WebAssembly/wabt, Jun. 2026. [Online]. Available:
  \url{https://github.com/WebAssembly/wabt/pull/2769}
\BIBentrySTDinterwordspacing

\bibitem{liu_recompile_more}
\BIBentryALTinterwordspacing
C.~Liu, E.~Raff, and K.~Micinski, ``When llm decompilers recompile more and
  preserve less,'' no. arXiv:2609.05370, Sep. 2026, arXiv:2609.05370 [cs.CR].
  [Online]. Available: \url{http://arxiv.org/abs/2609.05370}
\BIBentrySTDinterwordspacing

\bibitem{crupi_llm_judge}
\BIBentryALTinterwordspacing
G.~Crupi, R.~Tufano, A.~Velasco, A.~Mastropaolo, D.~Poshyvanyk, and G.~Bavota,
  ``On the effectiveness of llm-as-a-judge for code generation and
  summarization,'' \emph{IEEE Transactions on Software Engineering}, vol.~51,
  pp. 2329--2345, 2025. [Online]. Available:
  \url{https://api.semanticscholar.org/CorpusID:279911233}
\BIBentrySTDinterwordspacing

\bibitem{bleu}
\BIBentryALTinterwordspacing
K.~Papineni, S.~Roukos, T.~Ward, and W.-J. Zhu, ``{B}leu: a method for
  automatic evaluation of machine translation,'' in \emph{Proceedings of the
  40th Annual Meeting of the Association for Computational Linguistics},
  P.~Isabelle, E.~Charniak, and D.~Lin, Eds.\hskip 1em plus 0.5em minus
  0.4em\relax Philadelphia, Pennsylvania, USA: Association for Computational
  Linguistics, Jul. 2002, pp. 311--318. [Online]. Available:
  \url{https://aclanthology.org/P02-1040/}
\BIBentrySTDinterwordspacing

\bibitem{codebleu}
\BIBentryALTinterwordspacing
S.~Ren, D.~Guo, S.~Lu, L.~Zhou, S.~Liu, D.~Tang, N.~Sundaresan, M.~Zhou,
  A.~Blanco, and S.~Ma, ``Codebleu: a method for automatic evaluation of code
  synthesis,'' no. arXiv:2009.10297, Sep. 2020, arXiv:2009.10297 [cs.SE].
  [Online]. Available: \url{http://arxiv.org/abs/2009.10297}
\BIBentrySTDinterwordspacing

\bibitem{humaneval}
\BIBentryALTinterwordspacing
M.~Chen, J.~Tworek, H.~Jun, Q.~Yuan, H.~P. d.~O. Pinto, J.~Kaplan, H.~Edwards,
  Y.~Burda, N.~Joseph, G.~Brockman, A.~Ray, R.~Puri, G.~Krueger, M.~Petrov,
  H.~Khlaaf, G.~Sastry, P.~Mishkin, B.~Chan, S.~Gray, N.~Ryder, M.~Pavlov,
  A.~Power, L.~Kaiser, M.~Bavarian, C.~Winter, P.~Tillet, F.~P. Such,
  D.~Cummings, M.~Plappert, F.~Chantzis, E.~Barnes, A.~Herbert-Voss, W.~H.
  Guss, A.~Nichol, A.~Paino, N.~Tezak, J.~Tang, I.~Babuschkin, S.~Balaji,
  S.~Jain, W.~Saunders, C.~Hesse, A.~N. Carr, J.~Leike, J.~Achiam, V.~Misra,
  E.~Morikawa, A.~Radford, M.~Knight, M.~Brundage, M.~Murati, K.~Mayer,
  P.~Welinder, B.~McGrew, D.~Amodei, S.~McCandlish, I.~Sutskever, and
  W.~Zaremba, ``Evaluating large language models trained on code,'' no.
  arXiv:2107.03374, Jul. 2021, arXiv:2107.03374 [cs.LG]. [Online]. Available:
  \url{http://arxiv.org/abs/2107.03374}
\BIBentrySTDinterwordspacing

\bibitem{mbpp}
\BIBentryALTinterwordspacing
J.~Austin, A.~Odena, M.~Nye, M.~Bosma, H.~Michalewski, D.~Dohan, E.~Jiang,
  C.~Cai, M.~Terry, Q.~Le, and C.~Sutton, ``Program synthesis with large
  language models,'' no. arXiv:2108.07732, Aug. 2021, arXiv:2108.07732 [cs.PL].
  [Online]. Available: \url{http://arxiv.org/abs/2108.07732}
\BIBentrySTDinterwordspacing

\bibitem{decompile_bench}
\BIBentryALTinterwordspacing
H.~Tan, X.~Tian, H.~Qi, J.~Liu, S.~Wang, G.~Zuchen, Q.~Luo, J.~Li, and
  Y.~Zhang, ``Decompile-bench: Million-scale binary-source function pairs for
  real-world binary decompilation,'' in \emph{The Thirty-ninth Annual
  Conference on Neural Information Processing Systems Datasets and Benchmarks
  Track}, 2025. [Online]. Available:
  \url{https://openreview.net/forum?id=vZ7fJntf0a}
\BIBentrySTDinterwordspacing

\bibitem{claude_code}
\BIBentryALTinterwordspacing
{Anthropic}, ``{Claude Code},'' 2026. [Online]. Available:
  \url{https://code.claude.com/docs/en/overview}
\BIBentrySTDinterwordspacing

\bibitem{gptoss}
\BIBentryALTinterwordspacing
OpenAI, S.~Agarwal, L.~Ahmad, J.~Ai, S.~Altman, A.~Applebaum, E.~Arbus, R.~K.
  Arora, Y.~Bai, B.~Baker, H.~Bao, B.~Barak, A.~Bennett, T.~Bertao, N.~Brett,
  E.~Brevdo, G.~Brockman, S.~Bubeck, C.~Chang, K.~Chen, M.~Chen, E.~Cheung,
  A.~Clark, D.~Cook, M.~Dukhan, C.~Dvorak, K.~Fives, V.~Fomenko, T.~Garipov,
  K.~Georgiev, M.~Glaese, T.~Gogineni, A.~Goucher, L.~Gross, K.~G. Guzman,
  J.~Hallman, J.~Hehir, J.~Heidecke, A.~Helyar, H.~Hu, R.~Huet, J.~Huh,
  S.~Jain, Z.~Johnson, C.~Koch, I.~Kofman, D.~Kundel, J.~Kwon, V.~Kyrylov,
  E.~Y. Le, G.~Leclerc, J.~P. Lennon, S.~Lessans, M.~Lezcano-Casado, Y.~Li,
  Z.~Li, J.~Lin, J.~Liss, Lily, Liu, J.~Liu, K.~Lu, C.~Lu, Z.~Martinovic,
  L.~McCallum, J.~McGrath, S.~McKinney, A.~McLaughlin, S.~Mei, S.~Mostovoy,
  T.~Mu, G.~Myles, A.~Neitz, A.~Nichol, J.~Pachocki, A.~Paino, D.~Palmie,
  A.~Pantuliano, G.~Parascandolo, J.~Park, L.~Pathak, C.~Paz, L.~Peran,
  D.~Pimenov, M.~Pokrass, E.~Proehl, H.~Qiu, G.~Raila, F.~Raso, H.~Ren,
  K.~Richardson, D.~Robinson, B.~Rotsted, H.~Salman, S.~Sanjeev, M.~Schwarzer,
  D.~Sculley, H.~Sikchi, K.~Simon, K.~Singhal, Y.~Song, D.~Stuckey, Z.~Sun,
  P.~Tillet, S.~Toizer, F.~Tsimpourlas, N.~Vyas, E.~Wallace, X.~Wang, M.~Wang,
  O.~Watkins, K.~Weil, A.~Wendling, K.~Whinnery, C.~Whitney, H.~Wong, L.~Yang,
  Y.~Yang, M.~Yasunaga, K.~Ying, W.~Zaremba, W.~Zhan, C.~Zhang, B.~Zhang,
  E.~Zhang, and S.~Zhao, ``gpt-oss-120b \& gpt-oss-20b model card,'' no.
  arXiv:2508.10925, Aug. 2025, arXiv:2508.10925 [cs.CL]. [Online]. Available:
  \url{http://arxiv.org/abs/2508.10925}
\BIBentrySTDinterwordspacing

\bibitem{gemma4}
\BIBentryALTinterwordspacing
``\BIBforeignlanguage{en}{Gemma 4 model card}.'' [Online]. Available:
  \url{https://ai.google.dev/gemma/docs/core/model_card_4}
\BIBentrySTDinterwordspacing

\end{thebibliography}
